# Inferring cell–cell signaling interaction by integrating spatiotemporal dynamics of gene expression and cell morphology

Yixuan Chen[1], Hongli Wang[1,2,*], Guoye Guan[3,4,*]

[1] The State Key Laboratory for Artificial Microstructures and Mesoscopic Physics, School of Physics, Peking University, Beijing 100871, China

[2] Center for Quantitative Biology, Peking University, Beijing 100871, China

[3] Department of Systems Biology, Harvard Medical School, Boston 02115, USA

[4] Department of Data Science, Dana-Farber Cancer Institute, Boston 02215, USA

[*] Corresponding authors: Guoye Guan, Department of Systems Biology, Harvard Medical School, 210 Longwood Avenue, Boston 02115, USA, E-mail: guanguoye@gmail.com; Hongli Wang, School of Physics, Peking University, No. 5 Yiheyuan Road, Haidian District, Beijing 100871, China, E-mail: hlwang@pku.edu.cn

## Abstract

Intercellular signal transduction, where ligands bind to receptors to trigger cellular responses, is a crucial regulatory mechanism for cell fate determination, tissue patterning, and homeostasis. However, constrained by the molecular complexity and technological difficulties in tracking cellular responses over time, it remains challenging to systematically resolve one-to-one ligand–receptor transduction pathways and link them to downstream physiological events. Here, we developed a data-driven computational framework integrating single-cell gene expression profiles, spatial constraints, and 3D morphological features to systematically infer cell–cell signaling events, using Wnt signaling during *Caenorhabditis elegans* embryogenesis as an example. Candidate cell pairs were identified through high ligand and receptor expression under spatial constraints, with further support from expression asymmetry of Wnt/β-catenin asymmetry components and the morphological divergence between daughters of the receptor cell. Ultimately, 126 putative signaling pairs involving 29 candidate receptor cells are identified, supported by the high consistency of downstream gene divergence in both 412 fluorescent reporter genes and a single-cell transcriptome dataset covering over 20,000 genes. Candidate signaling pairs were associated with several developmental processes, including bilateral symmetry among embryonic progenitors of larval Wnt-responsive cells, potential intergenerational signal inheritance across developmental stages, apoptotic fate divergence with putative engulfment by sister or cousin cells, and successive signaling events during coelomocyte specification. By integrating molecular profiling, lineage tracing, and spatial morphodynamics, this framework not only provides testable targets for the experimental verification of signal sources, but also offers an extensive approach for systematically inferring signaling networks in other multicellular systems.

## Description of Authors

**Yixuan Chen** is a graduate student in the School of Physics at Peking University. Her research focuses on quantitative morphological analysis and developmental dynamics during *Caenorhabditis elegans* early embryogenesis.

**Guoye Guan** is a postdoctoral fellow Department of Systems Biology at Harvard Medical School. His research integrates computational approaches and experimental data to investigate multicellular dynamics, developmental patterning, and cell mechanics.

**Hongli Wang** is a professor in the School of Physics at Peking University. His research interests include nonlinear dynamics in biological systems, biological network dynamics, and spatiotemporal pattern formation.

## Introduction

Intercellular signal transduction, in which ligands secreted or presented on the surface of signaling cells bind to receptors on receiving cells and trigger downstream responses, is a fundamental biochemical process governing cell–cell communication [Bray, *Nat. Rev. Mol. Cell Biol.*, 2016; Armingol et al., *Nat. Rev. Genet.*, 2021]. A broad group of fundamental intercellular signaling pathways are evolutionarily conserved across animal species, including Wnt, Notch, Hedgehog, Nodal, Netrin, transforming growth factor-β (TGF-β) family pathways, and cytokine-mediated JAK–STAT signaling, as well as epidermal growth factor receptor (EGFR) and fibroblast growth factor (FGF) signaling [Pires-daSilva & Sommer, *Nat. Rev. Genet.*, 2003; Shen, *Development*, 2007; Lai Wing Sun et al., *Development*, 2011; Babonis & Martindale, *Philos. Trans. R. Soc. Lond. B Biol. Sci.*, 2017]. These pathways perform diverse functions across developmental and physiological contexts, contributing to information exchange, metabolic regulation, and functional coordination in multicellular organisms [Hunter,

*Cell*, 2000; Purvis & Lahav, *Cell*, 2013; Efeyan et al., *Nature*, 2015]. During embryogenesis, spatially and temporally coordinated Wnt, Notch, TGF-β family, and Hedgehog signals help establish positional information and specify cell fates, thereby coordinating axis formation and organogenesis [Perrimon et al., *Cold Spring Harb. Perspect. Biol.*, 2012; Massagué, *Nat. Rev. Mol. Cell Biol.*, 2012; Bray, *Nat. Rev. Mol. Cell Biol.*, 2016]. In adult tissues, stem cells depend on niche-derived signals, including Wnt, Notch ligands and bone morphogenetic proteins (BMPs), to support tissue maintenance and regeneration by regulating the delicate balance between multipotency and differentiation [Li & Xie, *Annu. Rev. Cell Dev. Biol.*, 2005; Clevers et al., *Science*, 2014]. Furthermore, during immune responses, T cell receptor signaling helps tune the homeostasis between immune activation and tolerance [Tanaka & Sakaguchi, *Annu. Rev. Immunol.*, 2026]. Conversely, dysregulation of core cascades can contribute to severe pathological outcomes. For instance, aberrant Notch activation drives T cell acute lymphoblastic leukemia [Aster et al., *Annu. Rev. Pathol.*, 2017; Shi et al., *Signal Transduct. Target. Ther.*, 2024], while the hyperactivation of Wnt or EGFR pathways is associated with tumor initiation, progression, and metastasis [Hu & Li, *Mol. Cancer*, 2010; Nusse & Clevers, *Cell*, 2017]. Additionally, excessive TGF-β signaling promotes extracellular matrix accumulation and fibrosis, including renal fibrosis [Meng et al., *Nat. Rev. Nephrol.*, 2016]. Therefore, systematically deciphering intercellular signaling networks is crucial not only for elucidating the fundamental principles of multicellular development and physiological responses, but also for understanding and therapeutically intervening in the pathogenesis of diseases [Xue et al., *Signal Transduct. Target. Ther.*, 2025] (Figure 1).

Despite their indispensable biological roles, signaling pathways remain difficult to resolve into comprehensive communication networks because of both biological complexity and technical limitations. At the molecular level, diverse ligand–receptor interactions, pathway crosstalk, and context-dependent responses complicate the interpretation of signaling across developmental stages and cell types [Armingol et al., *Nat. Rev. Genet.*, 2021]. Taking mammalian Wnt signaling as an example, the genome encodes 19 Wnt ligands and 10 Frizzled receptors, generating immense combinatorial diversity that triggers distinct downstream profiles [Steinhart & Angers, *Development*, 2018]. At the tissue level, increasing cell numbers, tissue dimensions, and dynamic cellular rearrangements during vertebrate development further complicate continuous *in vivo* observation [Friedl & Gilmour, *Nat. Rev. Mol. Cell Biol.*, 2009; McDole et al., *Cell*, 2018]. Although single-cell and spatial transcriptomics have revolutionized high-dimensional profiling, single-cell RNA sequencing does not directly track cell ancestry [Kester & van Oudenaarden, *Cell Stem Cell*, 2018; Longo et al., *Nat. Rev. Genet.*, 2021], while conventional spatial transcriptomic assays capture snapshots rather than continuously follow the same developing tissue [Bressan et al., *Science*, 2023]. Time-lapse 3D imaging enables continuous observation of cellular dynamics [Bao et al., *Proc. Natl. Acad. Sci. U. S. A.*, 2006; Keller et al., *Science*, 2008], but limited imaging depth and phototoxicity constrain prolonged imaging at sufficient spatiotemporal resolution [Keller et al., *Science*, 2008; Laissue et al., *Nat. Methods*, 2017; McDole et al., *Cell*, 2018]. Computationally, accurate segmentation of cell membrane boundaries and sustained cell tracking remain challenging in densely packed, dynamically changing tissues [Ulman et al., *Nat. Methods*, 2017; Cao et al., *Nat. Commun.*, 2020]. Together, these limitations hinder the joint acquisition of dynamic gene expression, reliable lineage histories, and cellular spatial information throughout development, complicating the assignment of signaling events to specific ligand–receptor cell pairs and their downstream responses [Wang et al., *Cell Regen.*, 2025].

Against these biological and technical challenges, the nematode *Caenorhabditis elegans* (*C. elegans*), characterized by its highly reproducible developmental program, invariant cell lineage, and stereotyped spatial organization, offers an experimentally tractable system for resolving one-to-one ligand–receptor communication [Sulston et al., *Dev. Biol.*, 1983; Guan et al., *Comput. Struct. Biotechnol. J.*, 2022]. Distinct from the damage of phototoxicity for human cells, the transparent embryo of *C. elegans* enabled prolonged three-dimensional observation with no apparent developmental impairment or detectable phototoxicity [Wu et al., *Proc. Natl. Acad. Sci. U. S. A.*, 2011; Wäldchen et al., *Sci. Rep.*, 2015; Laissue et al., *Nat. Methods*, 2017]. Specifically, *in vivo* 3D time-lapse imaging of dual-labeled cell nuclei and membranes enables lineage tracing and quantitative reconstruction of cell positions, shapes, and relative spatial arrangements during embryogenesis [Bao et al., *Proc. Natl. Acad. Sci. U. S. A.*, 2006; Murray et al., *Nat. Protoc.*, 2006; Boyle et al., *BMC Bioinformatics*, 2006; Cao et al., *Nat. Commun.*, 2020; Guan et al., *Nat. Commun.*, 2025]. Compared with the combinatorial complexity of Wnt signaling in mammals, the *C. elegans* genome encodes five Wnt ligands and four Frizzled receptors [Korswagen, *Bioessays*, 2002; Eisenmann, *WormBook*, 2005; Sawa & Korswagen, *WormBook*, 2013], which significantly facilitates dynamically tracking the lineage-resolved profiles of key signaling components at single-cell resolution using fluorescent reporters [Murray et al., *Genome Res.*, 2012; Du et al., *Cell*, 2014; Ma et al., *Nat. Methods*, 2021]. Together, these experimental capabilities and molecular resources provide a foundation for integrating spatial, lineage, and expression information for systematically decoding signaling networks and their roles in cell fate determination [Chen et al., *Genetics*, 2018; Packer et al., *Science*, 2019].

Building on these experimental advantages, studies in *C. elegans* have provided significant insights into Wnt signaling, an evolutionarily conserved pathway with diverse roles in animal development and tissue homeostasis [Sawa & Korswagen, *WormBook*, 2013; Loh et al., *Dev. Cell*, 2016]. In *C. elegans*, Wnt signaling likewise regulates multiple developmental processes, including cell fate specification, asymmetric cell division, cell migration, and synapse formation [Sawa & Korswagen, *WormBook*, 2013]. During early embryogenesis, P2-derived MOM-2/Wnt contributes to EMS polarization and the distinction between mesodermal and endodermal daughter-cell fates [Thorpe et al., *Cell*, 1997; Rocheleau et al., *Cell*, 1997]. During larval development, Wnt pathway activity regulates cell migratory direction and contributes to asymmetric seam-cell divisions and vulval precursor cell fate specification [Gleason & Eisenmann, *Dev. Biol.*, 2010; Sawa & Korswagen, *WormBook*, 2013; Minor et al., *Development*, 2013]. In *Drosophila*, Wingless/Wnt signaling regulates embryonic segment polarity and wing disc patterning [Klingensmith et al., *Genes Dev.*, 1994; Zecca et al., *Cell*, 1996]. In *Xenopus*, Wnt/β-catenin signaling contributes to anteroposterior neural patterning, whereas in *Hydra*, Wnt signaling is associated with head organizer formation and axial patterning [Kiecker & Niehrs, *Development*, 2001; Hobmayer et al., *Nature*, 2000]. In mammals, Wnt signaling supports intestinal stem cell maintenance, and its stimulation has been harnessed to sustain the long-term expansion of human intestinal organoids [Farin et al., *Nature*, 2016; Sato et al., *Gastroenterology*, 2011; Clevers, *Cell*, 2016]. The involvement of Wnt signaling in these developmental decisions across species provides a framework for investigating how extracellular cues coordinate cell polarity, asymmetric division, cell migration and the specification of distinct daughter-cell fates [Sawa & Korswagen, *WormBook*, 2013; Lam & Phillips, *Results Probl. Cell Differ.*, 2017].

Despite the diversity of its developmental functions, the core signal transduction architecture of the Wnt pathway remains highly conserved throughout metazoan evolution [MacDonald et al., *Dev. Cell*, 2009]. In the canonical Wnt pathway, Wnt ligands traverse the intercellular space to bind Frizzled family receptors and LRP5/6-type co-receptors on target cells, initiating intracellular signaling cascades [Niehrs, *Nat. Rev. Mol. Cell Biol.*, 2012]. In the absence of Wnt inputs, a destruction complex promotes the phosphorylation of cytoplasmic β-catenin, leading to its ubiquitination and subsequent proteasomal degradation. However, upon receptor activation, inhibition of the destruction complex allows the stabilized β-catenin to accumulate and translocate into the nucleus, where it cooperates with TCF/LEF and transcriptional co-activators to promote target gene expression [MacDonald et al., *Dev. Cell*, 2009; Nusse & Clevers, *Cell*, 2017]. This progression from extracellular signal recognition to intranuclear transcriptional responses provides a conserved molecular foundation by which Wnt signaling orchestrates complex cellular networks and developmental patterning across diverse species. In *C. elegans*, the specialized Wnt/β-catenin asymmetry pathway regulates many asymmetric divisions by establishing different nuclear levels of downstream effectors in sister cells, thereby promoting distinct transcriptional states and cell fates [Jackson & Eisenmann, *Cold Spring Harb. Perspect. Biol.*, 2012; Lam & Phillips, *Results Probl. Cell Differ.*, 2017]. Linking candidate ligand sources to responding cells and the activity of their descendants therefore offers a route to identifying candidate one-to-one ligand–receptor cell pairs.

In this study, we developed a computational pipeline that integrates dynamic gene expression profiles, spatial constraints, and cell morphology to systematically infer signaling networks and link them to downstream differentiation events. First, we combined gene expression profiles with spatial constraints to identify foundational communication pairs comprising cells with high ligand and receptor expression. Next, to evaluate whether the candidate receptor cells possess the characteristics of phenotypic differentiation, we incorporated the asymmetric expression patterns of downstream Wnt/β-catenin asymmetry pathway (WBA) components and the morphological heterogeneity between daughter cells as quantitative evidence supporting putative Wnt responses. Finally, the putative Wnt receptor cells were mapped to specific developmental events, including the asymmetric distribution of downstream target genes, lineage inheritance with larval Wnt responses in hypodermal seam cells, apoptotic fate divergence, and coelomocyte specification. By connecting candidate ligand sources with specific receptor cells and descendant phenotypes, this analytical framework offers a generalized strategy for inferring space-related signaling pathways across species, providing candidate targets for subsequent validation.

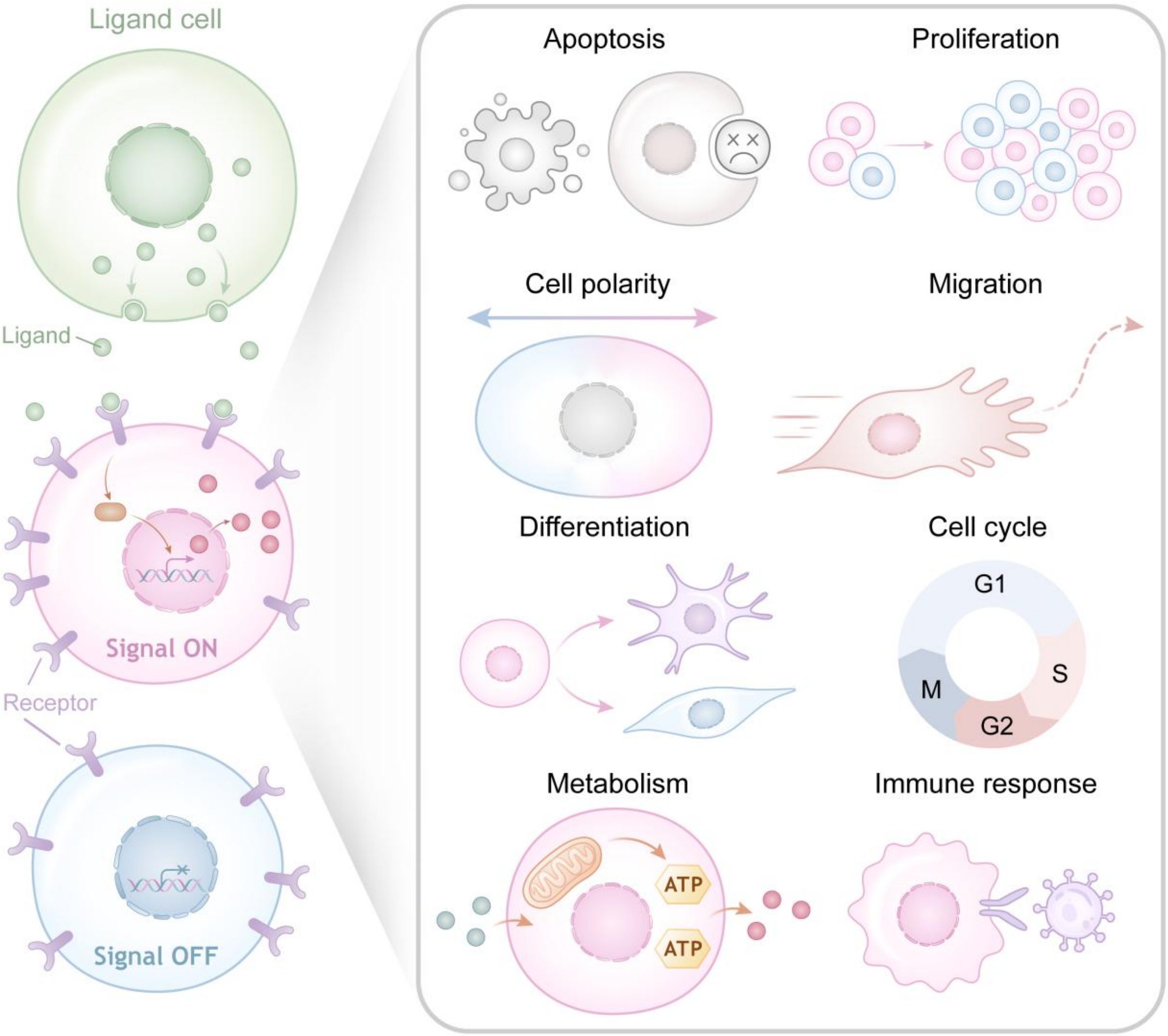

Figure 1. Intercellular signaling coordinates diverse cellular responses. Schematic illustrating ligand secretion by a source cell and receptor-mediated signal transduction in a receiving cell (pink, Signal ON), contrasted with a cell without ligand input (blue, Signal OFF). Receptor activation triggers intracellular signaling and gene regulation, influencing physiological processes like apoptosis, cell proliferation, cell polarity, migration, cell differentiation, and cell cycle progression, metabolism, and immune responses.

# Materials and Methods

## Data acquisition

### *Gene expression data source*

This study integrated 654 spatiotemporal fluorescent reporter datasets from seven previously published studies, covering a total of 412 genes [Murray et al., *Genome Res.*, 2012; Huang et al., *Bioinformatics*, 2017; Chen et al., *Genetics*, 2018; Packer et al., *Science*, 2019; Guan et al.,

*Dev. Genes Evol.*, 2020; Ma et al., *Nat. Methods*, 2021; Guan et al., *Nat. Commun.*, 2025]. Among these, 383 datasets were derived from protein fusion reporters, and 271 were from promoter fusion reporters.

The core temporal expression data utilized for Wnt communication inference comprised three ligand genes, three receptor genes, and three genes associated with the Wnt/β-catenin asymmetry (WBA) pathway. Specifically, the Wnt ligand profiles included *mom-2* [Guan et al., *Nat. Commun.*, 2025], *cwn-1* [Murray et al., *Genome Res.*, 2012; Packer et al., *Science*, 2019], and *cwn-2* [Guan et al., *Nat. Commun.*, 2025]. The Wnt receptor profiles consisted of *mom-5*, *mig-1*, and *cfz-2* [Guan et al., *Nat. Commun.*, 2025]. The downstream Wnt/β-catenin asymmetry (WBA) components included *pop-1* [Ma et al., *Nat. Methods*, 2021], alongside *sys-1* and *wrm-1* [Packer et al., *Science*, 2019]. These targeted expression profiles were employed to screen for candidate cells with high ligand or receptor expression, and to quantify the expression asymmetry of WBA-related components between the daughters of candidate receptor cells. To ensure comparability across diverse datasets, all raw expression values were min-max normalized to a scale of 0 to 1 (Figure 2A–C, Supplementary Figure S1A–C).

Additionally, to evaluate the downstream gene expression divergence of the candidate receptor descendants at a transcriptome-wide scale, we incorporated an embryonic single-cell RNA sequencing (scRNA-seq) dataset covering over 20,000 genes [Packer et al., *Science*, 2019]. This scRNA-seq dataset, in conjunction with the 412 fluorescent reporter profiles, provided complementary evidence of gene-expression divergence between daughter cells.

### *Cell–cell contact network and cell morphology*

To acquire high-precision spatial coordinates and 3D morphodynamic information, we integrated datasets from 25 wild-type *C. elegans* embryos, comprising 8 uncompressed embryos and 17 embryos subjected to longitudinal mechanical compression [Cao et al., *Nat. Commun.*, 2020; Guan et al., *Nat. Commun.*, 2025]. All the data were collected via dual-channel confocal *in vivo* time-lapse imaging (GFP-tagged nuclei and mCherry-tagged plasma membranes), yielding real-time 3D nuclear coordinates, division timings, and high-resolution 3D cellular morphological reconstructions based on membrane segmentation.

The 8 uncompressed embryonic datasets span developmental stages from prior to the 4-cell stage up to the ~550-cell stage, with a temporal resolution of less than 1.5 minutes, capturing 1,210 uniquely identified cells (Figure 2D). In our computational pipeline, this dataset was extensively utilized to: (i) screen for conserved physical contacts between candidate ligand and receptor cells; (ii) quantify geometric morphological heterogeneity among candidate receptor descendants; (iii) generate 3D morphological visualizations; and (iv) compute dynamic cell–cell contact areas and internuclear distances for putative engulfment relationship analyses.

The 17 mechanically compressed embryonic datasets span from prior to the 4-cell stage to approximately the 350-cell stage, with a time interval of 1.39 minutes, tracking 1,064 cells. In order to identify reliable Wnt signaling pairs, this dataset was exclusively incorporated to extract robust physical contact networks that are conserved despite mechanical perturbation. Specifically, using the continuous cell–cell contact matrices derived from both datasets, a given cell pair was defined as a “highly conserved physical contact pair” if they exhibited valid physical adjacency for at least one temporal frame during their co-existent period across all 25 embryos.

To integrate expression and morphological datasets, we used conserved cell identities as a common reference across embryos and measurement modalities. An average embryonic lineage tree was constructed from the birth and division times of corresponding cells in the eight uncompressed wild-type embryos. Expression time series were linearly mapped onto the lifespan intervals of the corresponding cells in this average tree without interpolation of expression values, and missing values were retained. The average lineage tree was used for gene-expression analyses, whereas spatial and morphological measurements were analyzed in their original embryos and linked to expression data by cell identity.

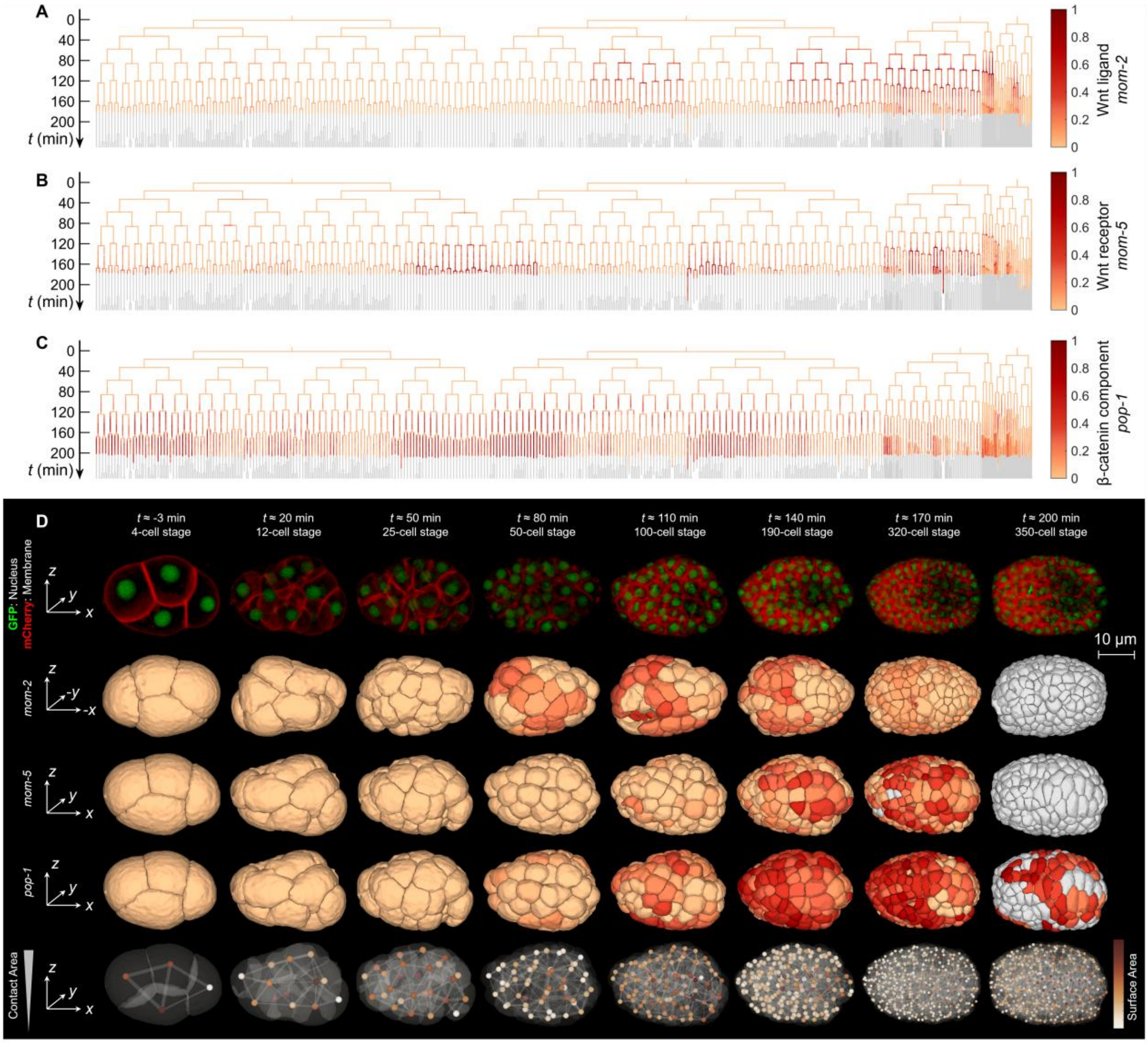

Figure 2. Quantitative spatiotemporal profiling of *C. elegans* embryogenesis, integrating dynamic gene expression, 3D morphological reconstructions, and cell–cell contact networks. (A-C) Spatiotemporal expression dynamics of Wnt-related proteins, mapped onto the invariant cell lineage tree averaged across eight wild-type embryos. The color bar indicates normalized expression levels (0 to 1). Panels show representative expression profiles for (A) a Wnt ligand (*e.g.*, *mom-2*) [Guan et al., *Nat. Commun.*, 2025], (B) a Wnt receptor (*e.g.*, *mom-5*) [Guan et al., *Nat. Commun.*, 2025], and (C) a representative WBA component (*e.g.*, *pop-1*) [Ma et al., *Nat. Methods*, 2021]. Lineage profiles for all evaluated ligands (*i.e.*, *mom-2*, *cwn-1*, *cwn-2*), receptors (*i.e.*, *mom-5*, *mig-1*, *cfz-2*), and WBA components (*i.e.*, *pop-1*, *wrm-1*, *sys-1*) are provided in Supplementary Figure S1A–C, respectively. (D) Time-lapse spatial landscape of early embryogenesis, spanning the 4-cell to ~350-cell stages (with the frame just before the final division of the 4-cell stage defined as $t \approx 0$ min). The $1^{st}$ row shows the 3D projection of *in vivo* confocal fluorescence image stacks viewed along the $y$-axis, with nuclei labeled in green

(GFP) and plasma membranes in red (mCherry). The $2^{nd}$ to $4^{th}$ rows show 3D morphological reconstructions of individual cells based on membrane segmentation, pseudo-colored according to the normalized expression levels of *mom-2*, *mom-5*, and *pop-1*, respectively. Gray cells indicate missing expression data for the corresponding cell identities or developmental time points in the original datasets. The $5^{th}$ row shows the spatiotemporal cell–cell physical contact networks corresponding to each developmental stage. Nodes represent cell nuclei, with colors mapping to the total cell surface area (color bar at bottom right). Gray edges denote physical contacts between adjacent cells, where edge thickness visually scales with the contact area. The 3D Cartesian coordinate axes for the viewpoints are displayed on the left of each row. Scale bar, 10 μm.

## Identification of candidate cells with high ligand/receptor expression

Based on the normalized spatiotemporal expression profiles mapped onto the average embryonic lineage tree, we systematically screened for cells with high expression of specific Wnt ligand or receptor genes. For genes whose expression profiles were derived from multiple independent reporter systems or literature sources (*e.g.*, *cwn-1*), we computed the unweighted mean of all valid expression records for the identical cell at the corresponding time point to obtain a consensus expression level.

To effectively mitigate the interference of low-level background fluorescence while accounting for the fluctuation in overall expression abundance across different developmental stages, we implemented a dual-threshold binarization strategy. Specifically, a given cell $i$ was classified as a high-expression candidate for a specific gene if its expression level $E_{i,t}$ at *any* time point $t$ simultaneously exceeded two thresholds:

- Global baseline: The expression $E_{i,t}$ must exceed the maximum between $0.15$ (an empirical absolute threshold set to filter out global baseline noise) and the $75^{th}$ percentile of all valid spatiotemporal expression values for that gene across the entire embryo.
- Time-dependent threshold: The expression $E_{i,t}$ must exceed the $75^{th}$ percentile of the expression values among all cells with valid expression records at that time point.

Importantly, missing values were excluded from averaging, threshold estimation, and high-expression classification.

## Quantification and screening of downstream WBA component asymmetry

To identify candidate receptor cells exhibiting typical Wnt/β-catenin asymmetry (WBA) pathway responses, we quantified the expression divergence of key downstream components (*i.e.*, *pop-1*, *sys-1*, and *wrm-1*) between their daughter cells. For each specific gene, we extracted the maximum valid expression level across the entire lifespan of the anterior and posterior daughters (aggregating data from all literature sources and fusion reporter systems), denoted as $E_a^{\text{max}}$ and $E_p^{\text{max}}$, respectively. Subsequently, a relative asymmetry index ($A_{\text{WBA}}$) was calculated to quantify expression asymmetry between the sister cells:

$$A_{\text{WBA}} = \frac{E_a^{\text{max}} - E_p^{\text{max}}}{E_a^{\text{max}} + E_p^{\text{max}}}$$

which was assigned to the respective mother cell to characterize the degree of fate separation in its descendants. To prevent division by zero, the asymmetry index was set to zero by convention when both $E_a^{\text{max}}$ and $E_p^{\text{max}}$ were equal to 0.

Given the characteristic directionality of the canonical WBA pathway in driving cell fate divergence, our screening strategy simultaneously constrained both the “direction” and “magnitude” of the asymmetry. Specifically:

- Directional constraint: For the β-catenin-related SYS-1 and WRM-1, higher expression in the posterior daughter was required ($E_a^{\text{max}} < E_p^{\text{max}}$); conversely, for the transcriptional repressor POP-1, higher expression in the anterior daughter was mandated ($E_a^{\text{max}} > E_p^{\text{max}}$).
- Magnitude constraint: The absolute value of the asymmetry index ($|A_{\text{WBA}}|$) was required to strictly exceed the $75^{\text{th}}$ percentile of absolute asymmetry indices across the whole reference set for the same component, comprising all mother cells in the lineage with valid daughter expression records.

## Extraction of cell morphological features and quantification of sister cell heterogeneity

This study utilized 3D cellular morphological data from eight uncompressed wild-type embryos [Guan et al., *Nat. Commun.*, 2025], with physical cell boundaries reconstructed via 3D segmentation of membrane fluorescence signals from the raw datasets. For each cell at each recorded time point, we extracted the cell volume ($V$), surface area ($S$), and the volume ($V_{\text{convex}}$) and surface area ($S_{\text{convex}}$) of the corresponding 3D convex hull for each individual cell region. Simultaneously, principal component analysis (PCA) was employed to extract the lengths of the three principal axes of the equivalent ellipsoid, including the major ($a$), intermediate ($b$), and minor ($c$) axes, constrained by $a \geq b \geq c$. Based on these fundamental geometric parameters, we systematically calculated 14 quantitative morphological features, as detailed in Supplementary Table S1 [Guan et al., *Membranes*, 2024].

The morphological heterogeneity between sister cells served as supporting phenotypic evidence of downstream biological responses triggered by Wnt signaling [Marchini et al., *Front.*

*Cell Dev. Biol.*, 2021; Konforti et al., *Brief. Bioinform.*, 2026]. To obtain a representative morphological baseline value at the cellular level, we first calculated the time-averaged feature value for a specific cell across all time points spanning its entire lifespan within an individual embryo; subsequently, we computed the unweighted mean of these time-averaged values for identical cells (matched by lineage identity) across the eight wild-type embryos. Finally, a relative heterogeneity index ($H_X$) was calculated for the sister cells and assigned to the corresponding mother cell:

$$H_X = \left| \frac{\bar{X}_a - \bar{X}_p}{\bar{X}_a + \bar{X}_p} \right|$$

where $X$ represents a specific morphological feature, and $\bar{X}_a$ and $\bar{X}_p$ denote the averaged values for the anterior and posterior daughters, respectively. For each evaluated morphological feature, the heterogeneity threshold was set at the $75^{th}$ percentile of the heterogeneity indices across a global lineage reference set, comprising all mother cells with valid morphological records for their daughters. A mother cell was included in the morphological heterogeneity set if its daughters exhibited a heterogeneity index above the corresponding threshold for at least one feature.

## Systematic identification of candidate Wnt ligand–receptor communication pairs

To systematically identify candidate Wnt signaling pairs, we logically integrated upstream gene expression and spatial physical contact conditions with the downstream WBA component asymmetry and 3D morphological heterogeneity of the receptor cells’ descendants. First, we applied a union operation to the sets of cells highly expressing each individual ligand and receptor gene, yielding the global candidate ligand cell set and candidate receptor cell set (*i.e.*, a cell qualified if it highly expressed at least one corresponding ligand or receptor gene). Subsequently, we incorporated the highly conserved physical contact relationship derived from the 25 embryos, retaining only the “ligand–receptor” pairs that exhibited conserved topological adjacency. This step constructed an upstream candidate communication network representing potential signal input sources.

Second, for the downstream response screening, we evaluated both the molecular expression asymmetry of WBA components and the morphological divergence between sister cells. For the components *pop-1*, *sys-1*, and *wrm-1*, if the expression asymmetry in a mother cell’s daughters satisfied both the directional and magnitude thresholds for any single component, the mother cell was included in the WBA-responsive candidate set (*i.e.*, the union of the screening results from the three components). Similarly, if the sister cells satisfied the heterogeneity threshold for at least one of the 14 morphological features, their corresponding mother cell was included in the candidate set exhibiting morphological heterogeneity. We then applied an intersection operation to these two sets, yielding the final downstream candidate receptor cells supported by both molecular and morphological divergence.

Finally, only the directed communication edges were retained where the source node was a ligand cell and the target node satisfied the receptor-expression and downstream asymmetric response criteria, thereby forming the final Wnt candidate communication network. Within this signaling communication network, a putative receptor cell could be linked to multiple candidate ligand sources. The computational pipeline can be rigorously formulated using the following set relations:

$$L = \bigcup_{l} L_l,\ R = \bigcup_{r} R_r,\ W = \bigcup_{g} W_g,\ M = \bigcup_{k=1}^{14} M_k$$

$$P_{\text{final}} = \{(i,j) \mid i \in L,\ j \in R \cap W \cap M,\ C_{ij} = 1\}$$

where $L_l$ and $R_r$ are the sets of cells highly expressing the specific ligand gene $l \in$ {*mom-2*, *cwn-1*, *cwn-2*} and receptor gene $r \in$ {*mom-5*, *mig-1*, *cfz-2*}, respectively; $W_g$ is the set of mother cells satisfying the expression asymmetry conditions for WBA component $g \in$ {*pop-1*, *sys-1*, *wrm-1*}; $M_k$ is the set of mother cells satisfying the morphological heterogeneity threshold for the $k$-th morphological feature (out of 14); $C_{ij} = 1$ denotes the binarized spatial contact state (*i.e.*, cells $i$ and $j$ exhibited at least one frame of physical contact across all 25 embryos); and $P_{\text{final}}$ represents the final output set of putative Wnt signaling pairs directed from ligand cell $i$ to receptor cell $j$.

## Quantitative analysis of downstream gene expression divergence between daughter cells

To systematically evaluate the downstream gene expression divergence in the descendants of candidate receptor cells, we quantitatively analyzed both the spatiotemporal fluorescent reporter profiles (covering 412 target genes) and the scRNA-seq dataset.

For the temporal fluorescent reporter data, the arithmetic mean of all valid expression values across the entire lifespan of a daughter cell was calculated as the representative expression level for a specific gene. A relative expression heterogeneity index ($H_E$) between sister cells was defined as:

$$H_E = \frac{\bar{E}_a - \bar{E}_p}{\bar{E}_a + \bar{E}_p}$$

where $\bar{E}_a$ and $\bar{E}_p$ denote the time-averaged expression levels in the anterior and posterior daughters, respectively. Positive and negative values indicate expression biases toward the anterior and posterior daughters, respectively (to prevent division by zero, $H_E$ is strictly defined as $0$ when both values equal zero). Additionally, to assess statistical significance, a Wilcoxon rank-sum test was performed by comparing the expression values recorded over the lifespans of the two daughter cells. Genes simultaneously satisfying statistical significance ($p < 0.1$) and substantial expression bias ($|H_E| > 0.5$) were defined as candidate differentiation marker genes for that specific sister cell pair.

For the scRNA-seq expression dataset, the same expression heterogeneity index formula was applied using the scRNA-seq expression values assigned to each cell. Genes with $|H_E| > 0.5$ were highlighted and pseudo-colored according to the direction of expression bias.

# Results

## A computational pipeline for inferring putative cell–cell signaling and its application to Wnt communication

We developed a computational framework that integrates gene expression profiles, spatial relationships between cells, and morphological features to infer candidate cell–cell signaling pairs (Figure 3A). First, binarization is executed on ligand and receptor expression profiles to identify candidate ligand-producing and receptor-expressing cells. Additional spatial constraints are applied to all possible combinations of these cells to obtain a fundamental set of candidate signaling pairs. Next, downstream molecular readouts and cellular morphological features are combined to assess differences between the daughters of candidate receptor cells that are consistent with specific biological processes. This framework yields candidate signaling pairs supported by both upstream communication and downstream differences between daughter cells, which can be adapted to different pathways by employing appropriate molecular readouts, spatial criteria, and phenotypic features. Here, we applied this framework to Wnt signaling events during *C. elegans* embryogenesis, based on the Wnt/β-catenin asymmetry (WBA) pathway.

In *C. elegans*, the Wnt/β-catenin asymmetry (WBA) pathway regulates many asymmetric divisions by establishing distinct nuclear levels of downstream effectors in sister cells [Phillips et al., *Proc. Natl. Acad. Sci. U. S. A.*, 2007; Jackson & Eisenmann, *Cold Spring Harb. Perspect. Biol.*, 2012]. In the representative anterior–posterior division illustrated here, the anterior daughter cell adopts a “Wnt OFF” state, characterized by the degradation of the β-catenin homolog SYS-1 and the nuclear accumulation of the transcriptional repressor POP-1 (TCF/LEF). Conversely, the posterior daughter assumes a "Wnt ON" state, where SYS-1 is stabilized to enter the nucleus, while WRM-1/LIT-1-dependent phosphorylation promotes POP-1 nuclear export, increasing the nuclear SYS-1-to-POP-1 ratio and favoring target gene activation [Sawa, *Curr. Top. Dev. Biol.*, 2012; Lam & Phillips, *Results Probl. Cell Differ.*, 2017] (Figure 3B). These reciprocal asymmetries provide tractable readouts of WBA pathway activity to infer Wnt-responding cells across the embryonic lineage [Maretto et al., *Proc. Natl. Acad. Sci. U. S. A.*, 2003; Mizumoto & Sawa, *Dev. Cell*, 2007; Zacharias et al., *PLoS Genet.*, 2015]. A well-characterized example is EMS polarization, in which P2-derived MOM-2/Wnt signals through MOM-5/Frizzled in EMS to promote the distinction between mesodermal (MS) and endodermal (E) fates [Thorpe et al., *Cell*, 1997; Rocheleau et al., *Cell*, 1997]. Time-resolved 3D reconstructions illustrate the contact between P2 and EMS and the subsequent differences in geometry between MS and E (Figure 3C). However, systematically linking potential responding cells to specific ligand sources remains challenging.

To implement the framework, we assembled spatiotemporal 3D morphological data from 25 wild-type embryos, comprising 8 uncompressed and 17 mechanically-compressed embryos [Cao et al., *Nat. Commun.*, 2020; Guan et al., *Nat. Commun.*, 2025]. We also integrated temporal fluorescent reporter profiles for genes encoding nine Wnt-related proteins, including three ligands (*i.e.*, *mom-2*, *cwn-1*, *cwn-2*), three receptors (*i.e.*, *mom-5*, *mig-1*, *cfz-2*), and three WBA components (*i.e.*, *pop-1*, *sys-1*, *wrm-1*) [Murray et al., *Genome Res.*, 2012; Packer et al., *Science*, 2019; Ma et al., *Nat. Methods*, 2021; Guan et al., *Nat. Commun.*, 2025], thereby mapping them onto the average lineage tree constructed from the eight uncompressed wild-type embryos.

Based on these multimodal data, we binarized the gene expression profiles to identify cell populations highly expressing specific ligands or receptors (see Materials and Methods). Our analysis identified 172, 53, and 146 cells with high expression of *mom-2*, *cwn-1*, and *cwn-2*, respectively, yielding a total of 322 unique candidate ligand cells (Supplementary Figure S2A, Supplementary Table S2). Similarly, 202, 18, and 160 cells showed high expression of *mom-5*, *mig-1*, and *cfz-2*, respectively, resulting in 314 unique candidate receptor cells (Supplementary Figure S2B, Supplementary Table S2). To impose spatial constraints on candidate signaling pairs, we used a conserved contact network containing 4,928 pairs across all 25 wild-type embryos (see Materials and Methods) [Farin et al., *Nature*, 2016; Guignard et al., *Science*, 2020]. Combining the conserved contact network with the highly expressing cell populations, we pinpointed 918 adjacent cell pairs with high expression of a ligand in one cell and a receptor in the other.

Furthermore, downstream molecular and morphological differentiation features were incorporated to retain candidate receptor cells whose daughters exhibited features consistent with putative Wnt responses. Considering the Wnt/β-catenin asymmetry (WBA) pathway as the molecular basis for evaluating downstream responses, we quantified the expression asymmetry of the three WBA components between sister cells. Asymmetric expression of *pop-1*, *sys-1*, and *wrm-1* was detected in the daughters of 77, 73, and 24 cells, respectively. In total, 152 candidate receptor cells were identified with daughter-cell expression asymmetry in at least one WBA component (Supplementary Figure S2C, Supplementary Table S2). In parallel, utilizing the morphological data from the eight uncompressed wild-type embryos, we calculated 14 morphological features across the developmental timeline, yielding 415 candidate receptor cells whose daughters exhibited morphological heterogeneity (Supplementary Table S2). Intersecting the WBA component asymmetry and morphological heterogeneity sets yielded a consensus of 99 cells satisfying both downstream divergence.

By comprehensively integrating ligand and receptor expression, spatial constraints, WBA component asymmetry, and daughter-cell morphological heterogeneity, our pipeline yielded 126 putative Wnt communication pairs. These pairs encompass 29 candidate receptor cells, which serve as the core targets for the subsequent developmental fate analyses (Table 1, Supplementary Table S3, Supplementary Figure S2D).

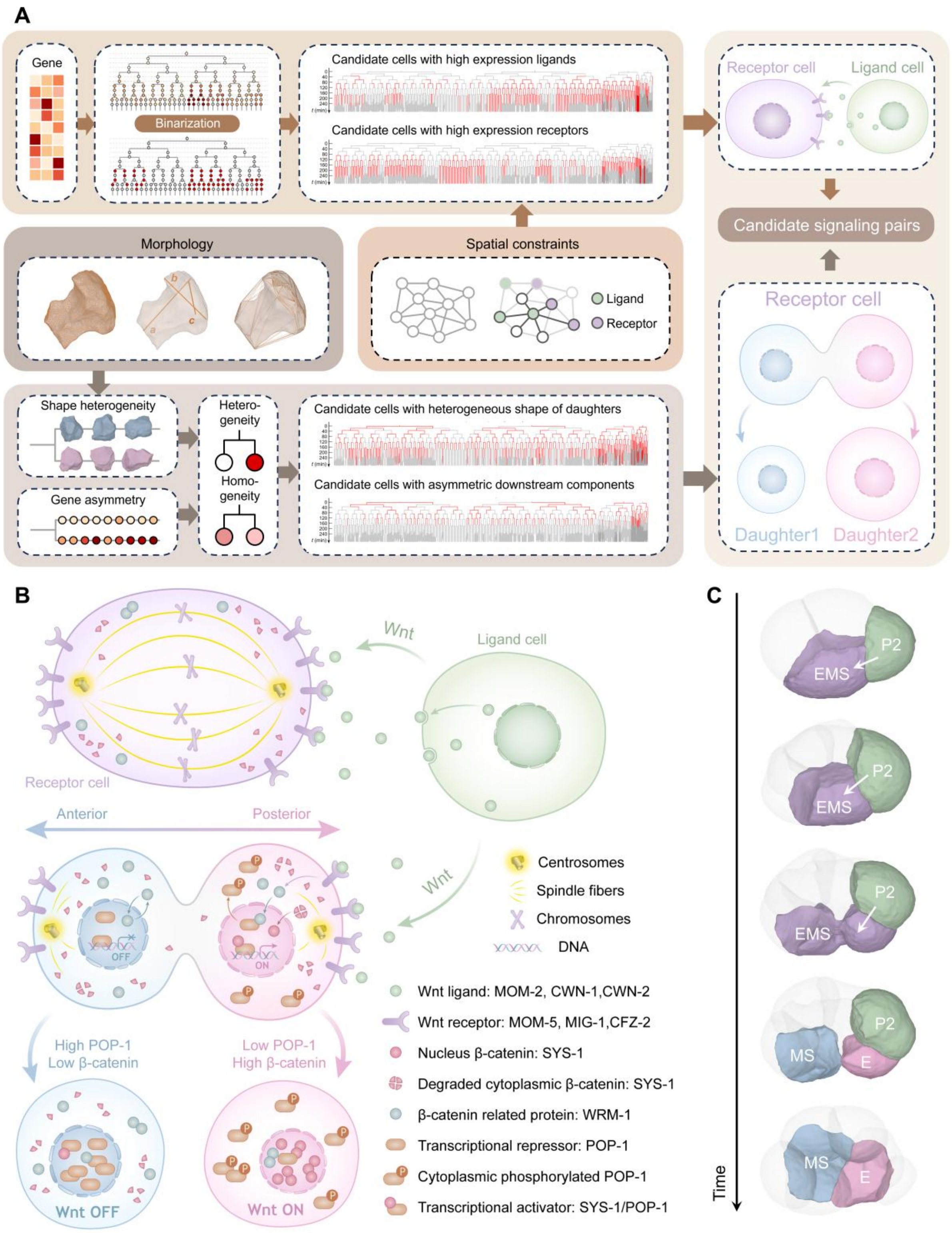

Figure 3. An integrative framework for systematically inferring cell–cell signaling and its implementation for the *C. elegans* Wnt/β-catenin asymmetry pathway. (A) Computational pipeline integrating gene expression profiles, spatial relationships, and cellular morphology. Ligand and receptor expression profiles are binarized to identify candidate source and receiving cells (top left). Spatial information, represented here by cell–cell contacts, constrains potential

communication pairs (middle). Pathway-associated molecular profiles provide downstream response readouts, while 3D cell reconstructions provide morphological features for quantifying heterogeneity between daughter cells (bottom left). Mother cells whose daughters satisfy both molecular and morphological criteria are retained as candidate receptor cells. Combining the upstream “ligand–receptor” pairing with downstream phenotypic response yields candidate signaling pairs (right). (B) Schematic of Wnt/β-catenin asymmetry (WBA) signaling in *C. elegans*. Wnt ligands (*e.g.*, MOM-2, CWN-1, CWN-2) are secreted by localized source cells and recognized by specific transmembrane receptors (*e.g.*, MOM-5, MIG-1, CFZ-2) on receptor cells. This intercellular communication polarizes the dividing receptor cell, orienting the centrosomes and spindle fibers along the anterior-posterior axis. The anterior daughter cell adopts a “Wnt OFF” state, characterized by the degradation of cytoplasmic β-catenin (SYS-1) and high nuclear accumulation of the transcriptional repressor POP-1 (resulting in low nuclear β-catenin levels). Conversely, the posterior daughter cell reaches a “Wnt ON” state, where the transduced signal directs a β-catenin-related protein (*e.g.*, WRM-1) to interact with POP-1, inducing its phosphorylation and subsequent export to the cytoplasm. Simultaneously, β-catenin (*e.g.*, SYS-1) is stabilized and translocated into the nucleus, where it binds POP-1 to form a transcriptional activator complex that initiates the expression of downstream effector molecules. (C) Time-resolved 3D reconstructions of the P2–EMS Wnt interaction, subsequent EMS division and its daughters MS and E. The ligand source cell P2 is shown in green, the receptor cell EMS in purple, the anterior daughter MS (mesodermal precursor) in blue, and the posterior daughter E (endoderm precursor) in pink; other cells are shown in translucent gray. White arrows indicate the direction of Wnt signaling from P2 to EMS, and time progresses from top to bottom.

Table 1. Putative Wnt receptor cells and their corresponding candidate ligand sources. This table lists the 29 candidate receptor cells identified by the computational screening pipeline ($1^{st}$ column). Column 2 denotes the specific Wnt receptor gene(s) highly expressed in each candidate receptor cell; Column 3 identifies the downstream WBA component(s) that exhibit asymmetric distribution between the corresponding daughter cells; and Column 4 lists candidate ligand source cells that highly express Wnt ligands and satisfy the spatial constraints with the corresponding putative receptor cell.

| Candidate receptor cell | Highly expressed receptor gene | WBA components with asymmetric daughter-cell expression | Candidate ligand cell list |
| --- | --- | --- | --- |
| ABalaappa | *cfz-2* | *sys-1* | ABalaaapp/ABalaapa/ABalaapaa/ABalaapap/MSpaaaa |
| ABalpapa | *cfz-2* | *pop-1* | ABalaapa/ABalpaap/ABalpapp/ABalppaa/MSaaa/MSaaaa |
| ABalppapa | *cfz-2* | *sys-1* | ABalppaa/ABalppaap/ABplpaaaa/MSapaa/MSapaaa/MSapaap |
| ABalppppa | *cfz-2* | *sys-1* | ABalpppap/ABalpppppa/ABplpaapa/MSapaa/MSapapa |
| ABalppppp | *mom-5/cfz-2* | *sys-1* | ABplpaapa/ABplpaapp/MSapap/MSapapa/MSapapp |
| ABaraaap | *cfz-2* | *pop-1* | ABaraaaa/ABaraapa/ABarpaaa |
| ABaraapap | *cfz-2* | *pop-1/sys-1* | MSaaapa |
| ABaraappp | *cfz-2* | *pop-1/sys-1* | MSaapaa/MSpaap/MSpaapa |
| ABarpapaa | *mom-5* | *sys-1* | ABarpaaaa |
| ABarpappp | *mom-5* | *sys-1* | MSppapp |
| ABplaaapp | *mom-5/cfz-2* | *sys-1* | MSapapp |
| ABplaapaa | *mom-5* | *sys-1* | ABalpppaa/ABalpppap |
| ABplaappa | *mom-5* | *sys-1* | ABalpppppp/ABplpaapp |
| ABplpaapp | *cfz-2* | *sys-1* | ABplpaaap/ABplpaapa/ABplppaa/ABplppaaa/MSapap/MSapapp |
| ABpraaaaa | *mom-5/cfz-2* | *sys-1* | MSppaaa |
| ABpraaapp | *mom-5/cfz-2* | *sys-1* | ABprpaaaa/ABprpaapa/MSppapa |
| ABpraapaa | *mom-5* | *sys-1* | ABprpaapa |
| ABprappap | *mom-5* | *sys-1* | ABprapapa/ABprapapaa/ABprapapap/ABprapapp/ABprapappa/ABprappaa/ABprapppa/ABprppapp/ABprpppaa |
| Caaap | *mom-5/mig-1* | *pop-1* | ABplapapp/Caap/Eplp/Eprp |
| Cpaaa | *mom-5/mig-1* | *sys-1* | ABprapapp/Epra/Eprp |
| Cpaap | *mom-5/mig-1* | *pop-1* | ABprapapp/Eplp/Eprp |
| Ear | *mom-5* | *pop-1/sys-1* | ABarappp/Eal/Epl/Epr/MSpap/MSpp/MSppa/MSppp |
| Epla | *mom-5* | *pop-1* | ABarppap/ABarppapa/Ealp/Earp/Eplp/Epra |
| MSaapaa | *mom-5* | *sys-1* | Eala/MSaaapa/MSaaapp/MSaapap/MSapaap/MSappa/MSappaa/MSpapaa |
| MSapapp | *mom-5* | *pop-1* | ABalpppppp/ABplpaapp/ABplppaaa/MSapapa/MSappa/MSappaa/MSappp/MSapppa |
| MSpaaap | *mom-5* | *sys-1* | MSaaaap/MSaaapa/MSpaaaa/MSpaap/MSpaapa/MSppaa/MSppaaa/MSppaap |
| MSpapaa | *mom-5* | *sys-1* | Ealp/Earp/MSaapaa/MSaapap/MSpaap/MSpaapp/MSpapap |
| MSppap | *mom-5* | *pop-1* | ABarappp/ABprpapa/MSppaa/MSpppa |
| MSppapa | *mom-5* | *pop-1* | ABprpaapa/ABprpaapaa/MSpaapa/MSppaap/MSppapp/MSpppaa |

## Validation of putative receptor cells based on downstream gene expression heterogeneity

To evaluate the reliability of our computational screening pipeline, we utilized the spatiotemporal expression profiles of 412 fluorescent reporter genes as complementary evidence of gene expression divergence between the daughters of putative Wnt receptor cells [Murray et al., *Genome Res.*, 2012; Huang et al., *Bioinformatics*, 2017; Chen et al., *Genetics*, 2018; Packer et al., *Science*, 2019; Guan et al., *Dev. Genes Evol.*, 2020; Ma et al., *Nat. Methods*, 2021; Guan et al., *Nat. Commun.*, 2025]. By applying the Wilcoxon rank-sum test and defining a relative heterogeneity index $(\bar{E}_a - \bar{E}_p)/(\bar{E}_a + \bar{E}_p)$, we systematically compared the temporal gene expression patterns between the anterior/left/dorsal ($\bar{E}_a$) and posterior/right/ventral ($\bar{E}_p$) daughters of the 29 candidate receptor cells (see Materials and Methods). Following the division of these receptor cells, a cluster of genes with heterogeneous expression between daughter cells are labeled (Figure 4A), among which typical marker genes defined by the absolute value of the relative expression heterogeneity index $|H_E| > 0.5$ and a statistical significance of $p < 0.1$ are cataloged in Supplementary Table S4. To further validate these findings at a transcriptomic scale, we extended our heterogeneity analysis to a single-cell RNA sequencing (scRNA-seq) dataset covering over 20,000 genes [Packer et al., *Science*, 2019], which were highly consistent with genes showing expression heterogeneity between daughter cells documented in previous research [Liu & Murray, *Genetics*, 2023] (Table 2, Figure 4B). ABalaappa, ABarpappp, ABplaaapp, Cpaaa, and Ear are not included in Figure 4B since the expression profiles for their daughters profiles were unavailable in the scRNA-seq dataset.

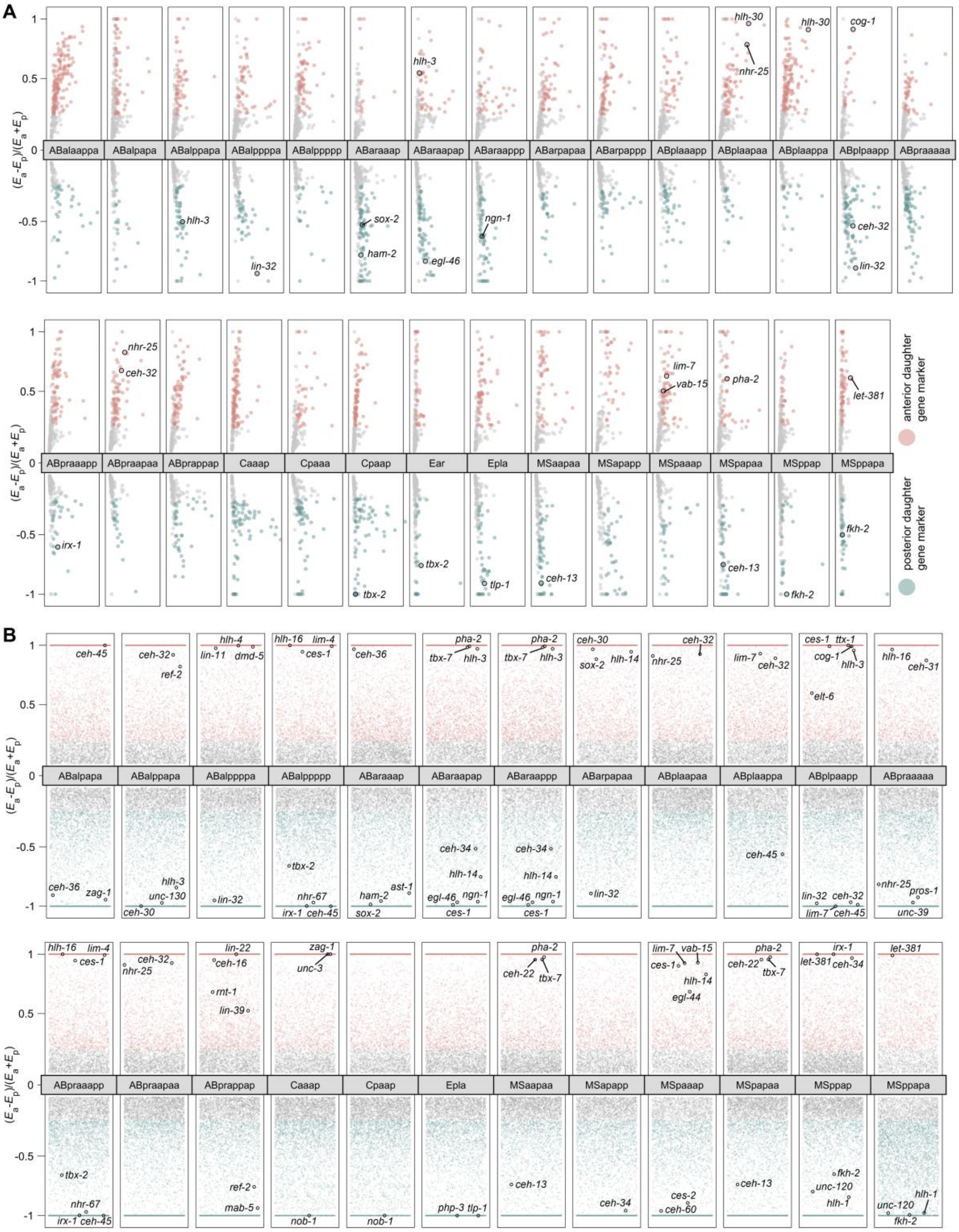

Figure 4. Downstream heterogeneous gene expression profiles in the daughters of candidate Wnt receptor cells. (A) Scatter plots illustrating the distribution of relative expression heterogeneity based on temporal fluorescent reporter profiles for 412 genes. The $y$-axis represents the relative heterogeneity index, defined as $(\bar{E}_a - \bar{E}_p)/(\bar{E}_a + \bar{E}_p)$, between the anterior ($\bar{E}_a$) and posterior ($\bar{E}_p$) daughters across the 29 candidate receptor cells. Red and teal

dots indicate marker genes specifically enriched in the anterior and posterior daughters, respectively (gray dots represent genes with no significant asymmetry). (B) Scatter plots showing the distribution of relative gene expression heterogeneity based on embryonic single-cell RNA sequencing (scRNA-seq) data. In both panels, specifically labeled data points (open circles with gene names) denote daughter-enriched marker genes whose expression patterns are highly consistent with experimentally validated targets previously reported in WormBook [Liu & Murray, *Genetics*, 2023] (detailed in Table 2). Five candidate receptor cells were excluded because daughter-cell expression profiles were unavailable in the scRNA-seq dataset.

Table 2. Multi-omics validation of daughter-enriched targets in the daughters of candidate receptor cells. The listed genes were identified via temporal fluorescent reporter profiles ($2^{nd}$ and $3^{rd}$ columns) or single-cell RNA sequencing (scRNA-seq) data ($4^{th}$ and $5^{th}$ columns). Importantly, these identified markers are highly consistent with experimentally validated targets reported in WormBook [Liu & Murray, *Genetics*, 2023]. Blank entries indicate that no marker meeting the criteria for inclusion in this table was identified from the available data; NA denotes unavailable daughter-cell expression data.

| | **Fluorescent reporter markers** | | **scRNA-seq markers** | |
| --- | --- | --- | --- | --- |
| **Candidate receptor cell** | **Daughter 1 anterior/left/dorsal** | **Daughter 2 posterior/right/ventral** | **Daughter 1 anterior/left/dorsal** | **Daughter 2 posterior/right/ventral** |
| ABalaappa | | | NA | NA |
| ABalpapa | | | *ceh-45* | *ceh-36/zag-1* |
| ABalppapa | | *hlh-3* | *ceh-32/ref-2* | *ceh-30/hlh-3/unc-130* |
| ABalppppa | | *lin-32* | *hlh-4/dmd-5/lin-11* | *lin-32* |
| ABalppppp | | | *ces-1/hlh-16/lim-4* | *ceh-45/irx-1/nhr-67/tbx-2* |
| ABaraaap | | *ham-2/sox-2* | *ceh-36* | *ast-1/ham-2/sox-2* |
| ABaraapap | *hlh-3* | *egl-46* | *tbx-7/pha-2/hlh-3* | *ceh-34/ngn-1/egl-46/hlh-14/ces-1* |
| ABaraappp | | *ngn-1* | *tbx-7/pha-2/hlh-3* | *ceh-34/ngn-1/egl-46/hlh-14/ces-1* |
| ABarpapaa | | | *hlh-14/sox-2/ceh-30* | *lin-32* |
| ABarpappp | | | NA | NA |
| ABplaaapp | | | NA | NA |
| ABplaapaa | *hlh-30/nhr-25* | | *nhr-25/ceh-32* | |
| ABplaappa | *hlh-30* | | *ceh-32/lim-7* | *ceh-45* |
| ABplpaapp | *cog-1* | *ceh-32/lin-32* | *hlh-3/ces-1/cog-1/elt-6/ttx-1* | *ceh-45/ceh-32/lim-7/lin-32* |
| ABpraaaaa | | | *ceh-31/hlh-16* | *nhr-25/pros-1/unc-39* |
| ABpraaapp | | *irx-1* | *ces-1/hlh-16/lim-4* | *ceh-45/irx-1/nhr-67/tbx-2* |
| ABpraapaa | *ceh-32/nhr-25* | | *nhr-25/ceh-32* | |
| ABprappap | | | *ceh-16/lin-39/rnt-1/lin-22* | *mab-5/ref-2* |
| Caaap | | | *unc-3/zag-1* | *nob-1* |
| Cpaaa | | | NA | NA |
| Cpaap | | *tbx-2* | | *nob-1* |
| Ear | | *tbx-2* | NA | NA |
| Epla | | *tlp-1* | | *tlp-1/php-3* |
| MSaapaa | | *ceh-13* | *ceh-22/pha-2/tbx-7* | *ceh-13* |
| MSapapp | | | | *ceh-34* |
| MSpaaap | *lim-7/vab-15* | | *lim-7/egl-44/ces-1/hlh-14/vab-15* | *ces-2/ceh-60* |
| MSpapaa | *pha-2* | *ceh-13* | *ceh-22/pha-2/tbx-7* | *ceh-13* |
| MSppap | | *fkh-2* | *let-381/ceh-34/irx-1* | *unc-120/hlh-1/fkh-2* |
| MSppapa | *let-381* | *fkh-2* | *let-381* | *unc-120/hlh-1/fkh-2* |

## Intergenerational inheritance and spatial symmetry of Wnt signaling responses

Although Wnt signaling has been widely studied, current research on downstream Wnt responses in *C. elegans* primarily focuses on EMS differentiation and other Wnt-related processes during L1 larval stages, involving processes such as regulating spindle rotation, cell fate specification, cell polarity establishment, and cell migration [Goldstein et al., *Dev. Cell*, 2006; Sawa & Korswagen, *WormBook*, 2013; Liu & Murray, *Genetics*, 2023] (known Wnt receptor cells and their functions are listed in Supplementary Table S5). However, there remains a lack of systematic understanding regarding the signaling networks in mid-to-late embryogenesis, particularly the cellular identities of the signal sources (ligand cells) and their intergenerational associations with larval phenotypes.

Notably, among the 29 candidate receptor cells identified in our pipeline, several are the embryonic progenitors of WBA-associated cells that have been previously reported at the L1 larval stage, suggesting intergenerational inheritance of Wnt signal transduction. Previous studies have shown that the WBA pathway is broadly involved in the asymmetric fate determination during the division of seam cells (*e.g.*, H1–H2, Supplementary Table S5) [Gleason & Eisenmann, *Dev. Biol.*, 2010; Lam & Phillips, *Results Probl. Cell Differ.*, 2017]. Our pipeline identified ABplaaapp and ABarpappp, the mothers of H0L/H1L and H0R/H1R, respectively. Tracing the lineage origins of these two putative communication pairs (Left: MSapapp→ABplaaapp; Right: MSppapp→ABarpappp)**,** we observed that the ancestors of their ligand sources (MSapa and MSppa) and receptor cells (ABplaaa and ABarpap) exhibit the characteristics of imperfect bilaterally symmetrical sublineages (Figure 5A) [Sulston et al., *Dev. Biol.*, 1983]. Following consecutive cell divisions and migration, their descendants are symmetrically distributed on the left and right sides of the embryo (Figure 5D). Membrane-based 3D reconstructions showed nearly synchronous, bilaterally corresponding spatial configurations of the two putative ligand–receptor cell pairs between 230 and 240 minutes after the four-cell stage (Supplementary Figure S3A). Furthermore, this spatial symmetry also showed corresponding patterns in the morphology of the descendants, where the anterior daughter H0 cells consistently display a lower Wilson flatness index, Huang shape factor, and Corey shape factor, alongside a higher Hayakawa flatness ratio, whereas the posterior H1 cells exhibit the opposite morphological features (Figure 5B). Interestingly, although several genes (*e.g.*, *cwn-2*, *ceh-19*, *mec-3*, *nhr-67*, and *hlh-14* highly expressed in H0; *sys-1* and *ets-4* highly expressed in H1) show similar expression patterns across this bilaterally symmetrical cell pair, the majority of the characteristic markers differed between the left and right lineages (Figure 5E). This suggests that while these receptor cells receive bilaterally symmetrical signals and possess homologous morphological features, they maintain relatively distinct gene expression profiles, which may serve to distinguish spatial arrangements along the left-right body axis.

Additionally, our pipeline identified ABprappap as a candidate Wnt receptor cell, whose anterior daughter is V3R (involved in the formation of seam/hypodermal cells) and posterior daughter is P7/8R (the progenitor of vulval cells and the ventral nerve cord) (Supplementary Figure S3B) [Sulston & Horvitz, *Dev. Biol.*, 1977; Sulston et al., *Dev. Biol.*, 1983]. Evidence shows that the Wnt pathway not only regulates the asymmetric differentiation of the V1–V6 cell groups but also acts as a core signal involved in the formation of the vulva from P3–P8 cells [Sternberg, *WormBook*, 2005; Eisenmann, *Dev. Biol.*, 2010]. Our analysis reveals that several candidate ligand cells are spatially related to ABprappap during the embryonic stage (Supplementary Figure S3C). Following ABprappap division, the posterior daughter cell (P7/8R) is more elongated than the anterior daughter (V3R), quantitatively reflected by a higher Elongation ratio and a lower Huang shape factor (Figure 5C). At the molecular level, 28 genes (*e.g.*, *ceh-54*, *ets-9*, and *mab-9*) were identified expression markers enriched in V3R, whereas 13 genes (*e.g.*, *svh-5*, *lin-12*, and *aptf-1*) are specifically enriched in P7/8R (Figure 5F).

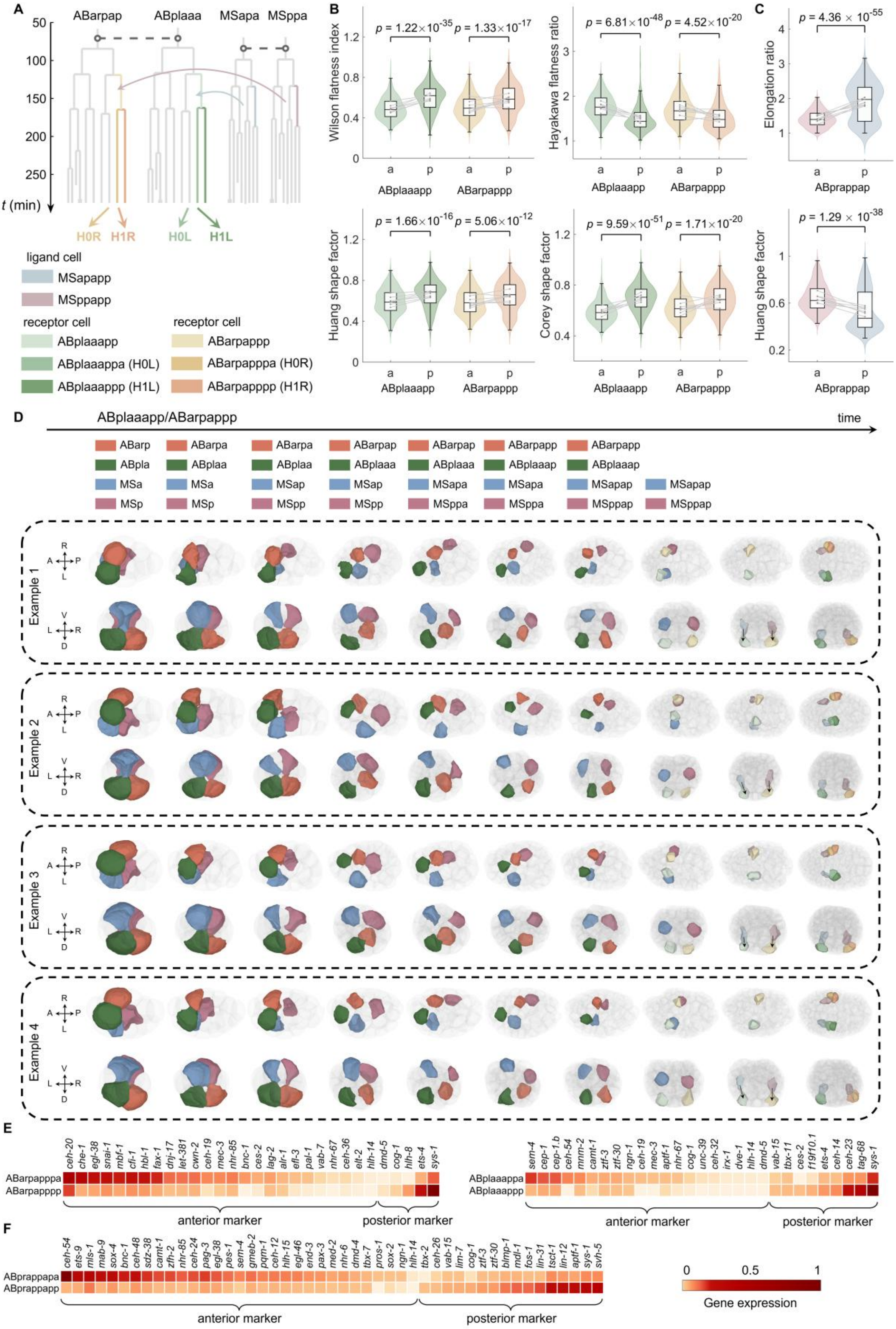

Figure 5. Inheritance associations of candidate Wnt signaling pathways and the spatially bilaterally symmetric transduction of the mother of H0/H1 cells. (A) Lineage relationships

between candidate ligand and receptor cells, where MSapapp → ABplaaapp (generating H0L/H1L) and MSppapp → ABarpappp (generating H0R/H1R) are located on the left and right sides, respectively. Colored branches highlight the candidate ligand cells, receptor cells, and their descendants, while gray branches represent the remaining lineages. Colored curved arrows indicate the inferred direction of signal transduction. Gray open circles connected by dashed lines denote ancestral cells with imperfect bilaterally symmetrical relationships. (B–C) Violin plots showing morphological feature divergence between the anterior (a) and posterior (p) daughters of candidate receptor cells (based on the Wilcoxon rank-sum test). (B) The anterior and posterior daughters of ABplaaapp and ABarpappp exhibit highly consistent morphological divergence trends in the Wilson flatness index, Hayakawa flatness ratio, Huang shape factor, and Corey shape factor. (C) The posterior daughter ABprappapp (P7/8R) displays a higher elongation ratio and a lower Huang shape factor compared to its anterior sister ABprappapa (V3R). Note that the violin plot contours encompass all time-point data from the eight uncompressed embryos, with gray lines connecting the time-averaged values of sister cells within the same embryo. Inset boxplots indicate the $25^{th}$, $50^{th}$ (median), and $75^{th}$ percentiles. (D) The 3D spatial arrangement of the H0/H1 progenitors and their candidate Wnt ligand source lineages throughout successive divisions and migrations in four representative uncompressed wild-type embryos (Samples 2, 5, 6, and 8). Within each dashed box (representing a single embryo), the top and bottom rows display cell positions at identical developmental stages from the anterior–posterior/left–right (A–P/L–R) and left–right/dorsal–ventral (L–R/D–V) viewing planes, respectively, with time progressing from left to right. During the early stages, the ABarp, ABpla, MSa, and MSp progenitors and their tracked descendants are color-coded in orange-red, dark green, blue, and pink, respectively (identities listed above the columns), while other cells are rendered in translucent gray. During the later stages, the candidate ligand cells MSapapp and MSppapp are denoted in light blue and dusty pink. The left receptor ABplaaapp and its daughters (H0L/H1L) are highlighted in greens, whereas the right receptor ABarpappp and its daughters (H0R/H1R) are highlighted in yellow-oranges. Black arrows indicate the inferred direction of Wnt signal transduction. Orientation markers: A, anterior; P, posterior; L, left; R, right; V, ventral; D, dorsal. (E–F) Heatmaps of differentially expressed marker genes in the daughters of (E) ABarpappp (left, H0R/H1R) and ABplaaapp (right, H0L/H1L), and (F) ABprappap (V3R and P7/8R). Each rectangular cell represents the time-averaged fluorescence reporter intensity of a specific gene, normalized from 0 to 1. Bottom brackets indicate marker genes specifically enriched in either the anterior or posterior daughters, corresponding to the gene lists in Supplementary Table S4.

## Apoptotic fate divergence and intra-lineage engulfment among descendants of Wnt receptor cells

Apoptosis, a form of programmed cell death, acts as a core mechanism for the development, tissue morphogenesis, and homeostasis of multicellular organisms [Kuida et al., *Nature*, 1996; Rosenblatt et al., *Curr. Biol.*, 2001; Fuchs & Steller, *Cell*, 2011; Monier et al., *Nature*, 2015]. In tumors or adult stem cell niches, Wnt functions as a survival factor to inhibit apoptosis [Chen et al., *J. Cell Biol.*, 2001; You et al., *J. Cell Biol.*, 2002; Pećina-Slaus, *Cancer Cell Int.*, 2010]. In *C. elegans* development, the Wnt signaling pathway not only induces apoptotic cell fates [Conradt et al., *Genetics*, 2016; Chai et al., *Cell Discov.*, 2022; Ma et al., *Biochimie*, 2023] (*e.g.*, the apoptosis of Q.pp, Supplementary Table S5), but its receptor components (*e.g.*, MOM-5/Frizzled) have also been shown to polarize adjacent engulfing cells, thereby mediating the clearance of local apoptotic corpses [Cabello et al., *PLoS Biol.*, 2010; Chai et al., *Cell Discov.*, 2022]. To investigate whether Wnt signaling participates in this process during embryogenesis, we focused on two candidate receptor cells, ABalaappa and ABarpapaa, whose daughter ABalaappaa and granddaughters ABarpapaaap and ABarpapaapa, respectively, reliably undergo programmed cell death [Sulston et al., *Dev. Biol.*, 1983] (Figure 6A, B). The lineage relationships and spatial contacts between these candidate receptor cells and their candidate ligand sources are shown in Supplementary Figure S4A–D.

To trace the most probable engulfing cells for each apoptotic cell, we utilized the spatial contact relationships and internuclear physical distances derived from nuclear tracking and cell membrane segmentation. On one hand, for each apoptotic cell, we tracked all neighboring cells throughout its lifespan and identified the neighbor with the maximum contact area in each frame, among which the one ranking first in the greatest proportion of frames was designated the most likely engulfing partner in that embryo. On the other hand, we quantified the internuclear distances between the apoptotic cell and its neighbors that exhibited conserved contact across the eight wild-type embryos. The analysis revealed that ABalaappaa is highly likely to be engulfed by its sister cell, ABalaappap, in seven of the eight embryos (excluding Sample 6) (Figure 6C), with shorter internuclear distances than those between ABalaappaa and the other examined neighbors (Figure 6D, Supplementary Figure S4G). Furthermore, Wnt signaling may regulate intra-lineage engulfment, as both ABarpapaaap and ABarpapaapa are highly likely to be engulfed by their shared cousin/sister cell, ABarpapaapp. Specifically, ABarpapaapp was identified as the most likely engulfing partner of its cousin ABarpapaaap in all eight embryos (Figure 6E, F, Supplementary Figure S4H, top) and of its sister ABarpapaapa in six embryos, excluding Samples 1 and 7 (Figure 6G, H, Supplementary Figure S4H, bottom).

To validate the likelihood of these related cells acting as engulfers from a morphodynamic perspective, we tracked the geometric evolution of the potential engulfing cells. Theoretical geometric models indicate that as a nearly spherical or ellipsoidal engulfing cell progressively surrounds and internalizes an apoptotic cell in 3D space, its morphological features (*i.e.*, general sphericity and Hayakawa roundness) decrease with increasing embedding depth (Supplementary Figure S4E, F). Notably, this theoretically predicted morphodynamic trend aligns closely with the morphological trajectories observed during the lifespans of the two potential engulfing cells (Figure 6J, L, Supplementary Figure S4J, L). This clearance pattern, which relies on tight spatial proximity and lineage relationships, aligns with previous biological observations not only in *C. elegans* but also in mammalian epithelial tissues, where surviving sister cells or closely related neighbors frequently act as “non-professional phagocytes” to promptly recognize and engulf apoptotic corpses [Hoeppner et al., *Nature*, 2001; Hatzold & Conradt, *PLoS Biol.*, 2008; Arandjelovic & Ravichandran, *Nat. Immunol.*, 2015].

To characterize apoptotic fate divergence among descendants of putative Wnt receptor cells, we quantified the volume and surface area variations in the receptor cells’ descendants across multiple division rounds. Results indicated that the division of ABalaappa generated daughters with extreme volume and surface area heterogeneity (Figure 6I, Supplementary Figure S4I), whereas ABarpapaa exhibited pronounced morphological heterogeneity between descendants across two consecutive divisions (Figure 6K, Supplementary Figure S4K). The daughters fated for apoptosis have smaller minimal initial volumes and surface areas, which decrease further during subsequent development. Conversely, the surviving cells undertaking the engulfment function inherited the largest volume allocation among their generation, supporting the observation that smaller daughters in asymmetric divisions are more prone to apoptosis [Hatzold & Conradt, *PLoS Biol.,* 2008]. Raw fluorescence images and membrane-based 3D reconstructions illustrated the spatial proximity and morphological states where the apoptotic cell membrane was in tight contact with or completely enveloped by the engulfing cell (Figure 6M, N).

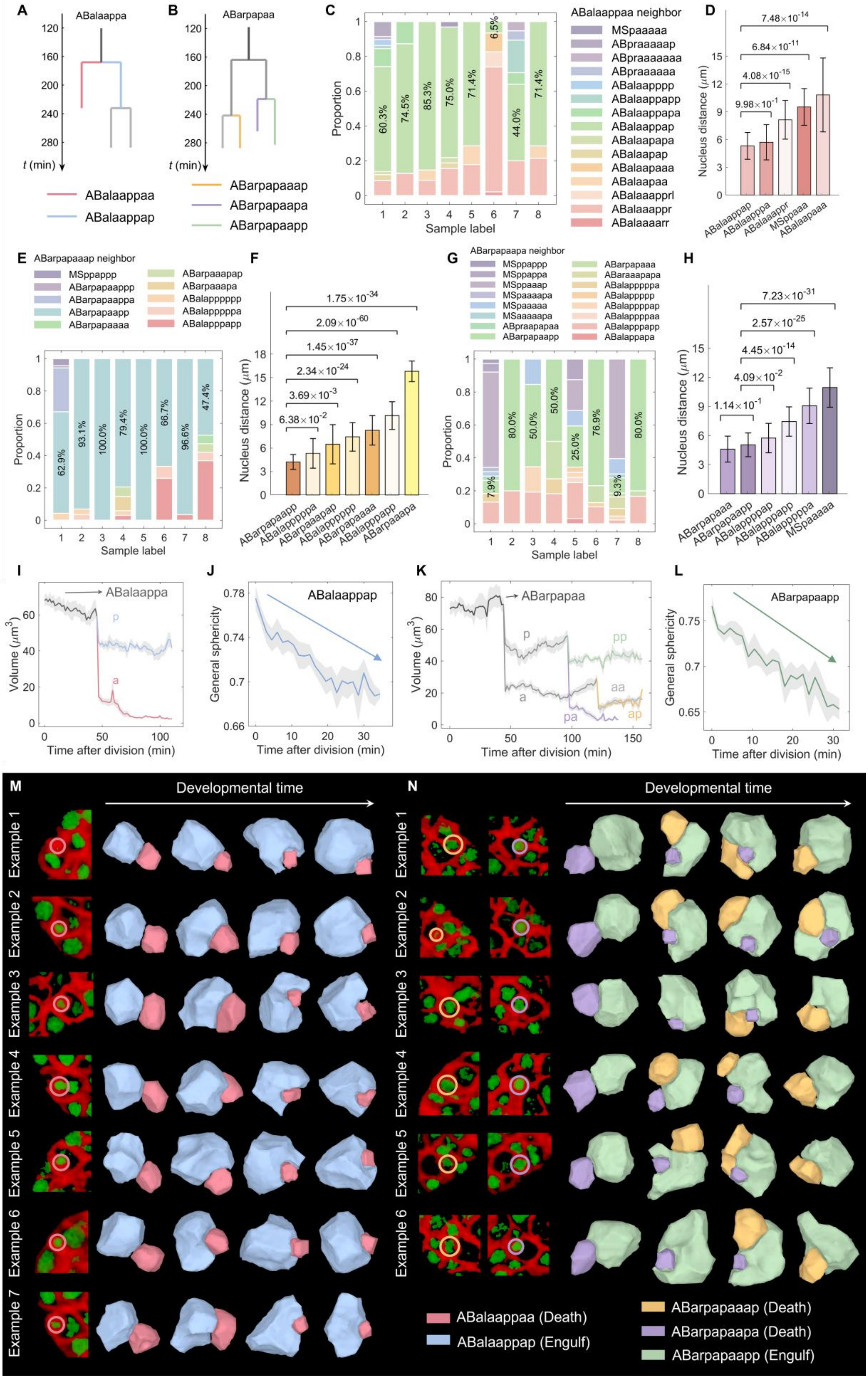

A
ABalaappa
120
160
200
240
280
$t$ (min)
ABalaappaa
ABalaappap
B
ABarpapaa
120
160
200
240
280
$t$ (min)
ABarpapaaap
ABarpapaapa
ABarpapaapp
C
Proportion
0 0.2 0.4 0.6 0.8 1
60.3%
74.5%
85.3%
75.0%
71.4%
6.5%
44.0%
71.4%
1 2 3 4 5 6 7 8
Sample label
ABalaappaa neighbor
MSpaaaaa
ABpraaaaap
ABpraaaaaaa
ABpraaaaaa
ABalaapppp
ABalaappapp
ABalaappapa
ABalaappap
ABalaapapa
ABalaapap
ABalaapaaa
ABalaapaa
ABalaaapprl
ABalaaappr
ABalaaaarr
D
Nucleus distance ($\mu$m)
0 3 6 9 12 15
$7.48 \times 10^{-14}$
$6.84 \times 10^{-11}$
$4.08 \times 10^{-15}$
$9.98 \times 10^{-1}$
ABalaappap
ABalaapppa
ABalaaappr
MSppaaa
ABalaapaaa
E
ABarpapaaap neighbor
MSppappp
ABarpapaappp
ABarpapaappa
ABarpapaapp
ABarpapaaaa
ABarpaaapap
ABarpaaapa
ABalapppppp
ABalapppppa
ABalapppapp
Proportion
0 0.2 0.4 0.6 0.8 1
62.9%
93.1%
100.0%
79.4%
100.0%
66.7%
96.6%
47.4%
1 2 3 4 5 6 7 8
Sample label
F
Nucleus distance ($\mu$m)
0 3 6 9 12 15 18
$1.75 \times 10^{-34}$
$2.09 \times 10^{-60}$
$1.45 \times 10^{-37}$
$2.34 \times 10^{-24}$
$3.69 \times 10^{-3}$
$6.38 \times 10^{-2}$
ABarpapaapp
ABalapppppa
ABarpaaapap
ABalapppppp
ABarpapaaaa
ABalapppapp
ABarpaaapa
G
ABarpapaapa neighbor
MSppappp
MSppappa
MSppaaap
MSpaaaapa
MSpaaaaa
MSaaaaapa
ABpraapapaa
ABarpapaapp
ABarpapaaa
ABaraaapapa
ABalapppppa
ABalappppp
ABalappppap
ABalappppaa
ABalapppapp
ABalappapa
Proportion
0 0.2 0.4 0.6 0.8 1
7.9%
80.0%
50.0%
50.0%
25.0%
76.9%
9.3%
80.0%
1 2 3 4 5 6 7 8
Sample label
H
Nucleus distance ($\mu$m)
0 3 6 9 12 15
$7.23 \times 10^{-31}$
$2.57 \times 10^{-25}$
$4.45 \times 10^{-14}$
$4.09 \times 10^{-2}$
$1.14 \times 10^{-1}$
ABarpapaaa
ABarpapaapp
ABalappppap
ABalapppapp
ABalapppppa
MSpaaaaa
I
Volume ($\mu m^3$)
0 20 40 60
ABalaappa
p
a
0 50 100
Time after division (min)
J
General sphericity
0.66 0.7 0.74 0.78
ABalaappap
0 10 20 30
Time after division (min)
K
Volume ($\mu m^3$)
0 20 40 60 80
ABarpapaa
p
a
pp
pa
aa
ap
0 50 100 150
Time after division (min)
L
General sphericity
0.65 0.7 0.75
ABarpapaapp
0 10 20 30
Time after division (min)
M
Developmental time
Example 1
Example 2
Example 3
Example 4
Example 5
Example 6
Example 7
ABalaappaa (Death)
ABalaappap (Engulf)
N
Developmental time
Example 1
Example 2
Example 3
Example 4
Example 5
Example 6
ABarpapaaap (Death)
ABarpapaapa (Death)
ABarpapaapp (Engulf)

Figure 6. Apoptotic fates and potential intra-lineage engulfment among descendants of putative Wnt receptor cells. (A–B) Lineage trees and division timings of the descendants of candidate Wnt receptor cells (A) ABalaappa and (B) ABarpapaa. (C–H) Inference of putative engulfing cells based on cell–cell contact areas and internuclear distances. The putative engulfer for ABalaappaa is identified as its sister cell ABalaappap; for both ABarpapaaap and ABarpapaapa, the shared putative engulfer is ABarpapaapp (acting as a cousin and sister, respectively). (C, E, G) Proportion of frames in which each neighbor maintains the maximum contact area with the specific apoptotic cell (C) ABalaappaa, (E) ABarpapaaap, and (G) ABarpapaapa across eight uncompressed wild-type embryos. Each stacked bar represents a single embryo, with colors distinguishing different neighbors. Percentages within the bars indicate the proportion of frames where the putative engulfer (ABalaappap in C; ABarpapaapp in E, G) acts as the maximum-contact neighbor. (D, F, H) Comparison of internuclear distances between the apoptotic cell (D) ABalaappaa, (F) ABarpapaaap, and (H) ABarpapaapa and its conserved neighbors, where comparisons within individual embryos are provided in Supplementary Figure S4G, H. *P*-values from the Wilcoxon rank-sum test are shown above. (I, K) Volume dynamics of (I) ABalaappa and its anterior/posterior daughters, and (K) ABarpapaa and its descendants across two consecutive divisions, with time $t = 0$ marking the birth of the receptor cell. (J, L) Temporal morphodynamics of the general sphericity for the putative engulfing cells (J) ABalaappap and (L) ABarpapaapp. Analyses in panels D, F, H, and I–L included embryos in which the indicated cell was identified as the most likely engulfing partner: Samples 1–5, 7, and 8 for D, I, and J (n = 7); Samples 1–8 for F (n = 8); and Samples 2–6 and 8 for H, K, and L (n = 6). In panels I–L, solid lines represent mean values, and shaded regions indicate standard deviation across the included embryos. (M–N) Raw confocal fluorescence images and membrane segmentation-based 3D reconstructions showing (M) the ABalaappaa–ABalaappap cell pairs across seven embryos, and (N) the ABarpapaaap, ABarpapaapa, and ABarpapaapp cell combinations across six embryos. In the raw images, green and red fluorescence denote nuclei and plasma membranes, respectively, with colored circles highlighting the nuclei of apoptotic cells. Each row corresponds to a single embryo, with developmental time progressing from left to right. The labels "Death" and "Engulf" specify the apoptotic and putative engulfing cells, respectively.

## Intergenerational transmission of Wnt signaling in coelomocyte specification

Of the six coelomocytes in adult *C. elegans* hermaphrodites, four are generated from the MS lineage during embryogenesis, while the remaining two arise from the post-embryonic M lineage [Amin et al., *Dev. Biol*., 2009]. A series of post-embryonic studies have demonstrated that the Wnt/β-catenin asymmetry (WBA) pathway is involved in regulating the fate differentiation between coelomocytes and muscle cells [Tian et al., *Development*, 2011; Planterose Jiménez et al., *bioRxiv*, 2024]. Embryonic studies also suggest that POP-1 may participate in the asymmetric division of the MS lineage to generate coelomocyte precursors, thereby affecting the final coelomocyte number [Owraghi et al., *Dev. Biol.*, 2010; Broitman-Maduro et al., *Development*, 2009]. However, the sources of Wnt signals and their corresponding receptor cell populations that determine embryonic coelomocyte specification remain incompletely resolved.

Through our screening pipeline, two consecutive embryonic progenitors of coelomocytes (*i.e.*, the mother cell MSppap and its daughter MSppapa) were both identified as candidate Wnt receptor cells (Figure 7A). We compared daughter-cell expression heterogeneity in the MSppapa and MSppapp branches using the 412 fluorescent reporter profiles and the scRNA-seq dataset. A subset of genes showed greater heterogeneity between the daughters of candidate receptor cell MSppapa, whose descendants adopt coelomocyte and muscle dual differentiation branch, than between the daughters of the non-candidate cell MSppapp, whose descendants adopt only muscle fates (Figure 7B, Supplementary Figure S5). Notably, *let-381*, a specific marker for coelomocyte precursors, showed preferential expression in the MSppapaa branch; in contrast, *duxl-1*, a muscle cell marker, was enriched in the MSppapap and MSppappx (*i.e.*, MSppappa and MSppappp) branches (Figure 7C, D). This characteristic distribution is consistent with previous molecular studies indicating that LET-381 typically acts synergistically with CEH-34 to not only regulate coelomocyte differentiation but also maintain their endocytic and intracellular degradation functions [Amin et al., *Dev. Biol.*, 2009; Amin et al., *Development*, 2010; Fares & Greenwald, *Genetics*, 2001].

Interestingly, by retrospectively tracing the spatial contact relationships of these two consecutive generations of receptor cells, we observed a direct lineage correspondence among their respective ligand cells. Specifically, the ligand cells (MSppaap and MSpppaa) acting on the daughter receptor cell MSppapa are the direct dividing descendants of the ligand cells (MSppaa and MSpppa) that act on the mother receptor cell MSppap (Figure 7E, Supplementary Table S3), indicating that Wnt communication may recur across successive generations during coelomocyte lineage specification. Furthermore, cell morphodynamic tracking revealed diverging geometric features between the coelomocyte and muscle branches across different generations. Although the early coelomocyte ancestor MSppapa exhibited a higher maximum projection sphericity and a lower Hayakawa flatness ratio, its daughter MSppapaa displayed completely opposite morphological trends after the coelomocyte fate was further specified (Figure 7F, G). Finally, morphological heterogeneity analysis across multiple division rounds suggested that the candidate receptor MSppapa exhibited higher division heterogeneity in both volume and surface area compared to its non-candidate sister cell MSppapp (Figure 7H).

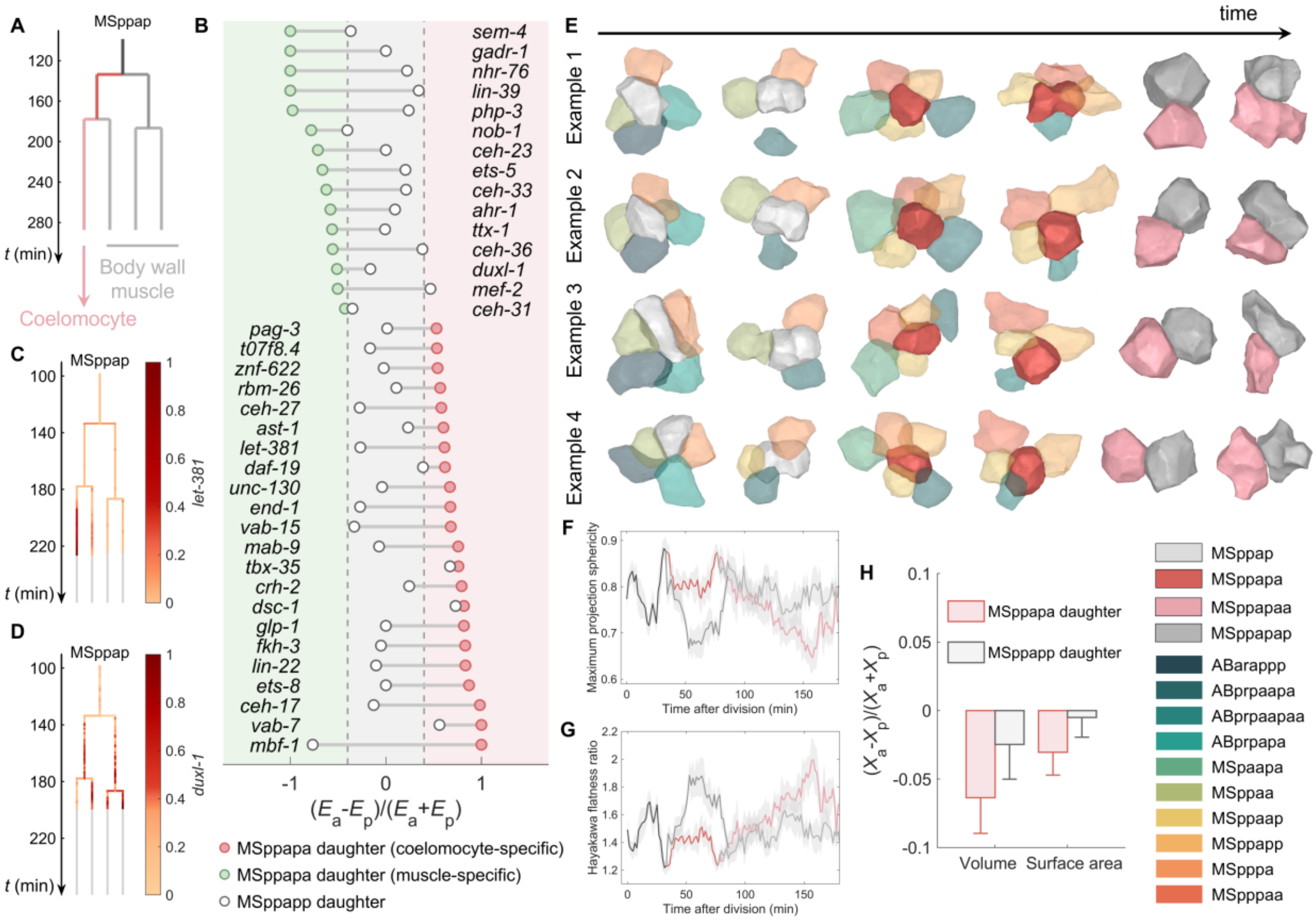

Figure 7. Consecutive generations of candidate Wnt receptor cells and descendant differentiation characteristics in the coelomocyte specification lineage. (A) Lineage tree, division timing, and terminal cell fates (coelomocyte vs. body wall muscle) of the MSppap descendants. (B) Comparison of downstream gene expression heterogeneity between the daughters of MSppapa (a candidate receptor cell whose descendants adopt coelomocyte and muscle fates) and its sister MSppapp (a pure muscle precursor). The relative heterogeneity is defined as $(E_a - E_p)/(E_a + E_p)$, where $E_a$ and $E_p$ denote the time-averaged fluorescence reporter intensities in the anterior and posterior daughters, respectively. Red and green solid dots indicate marker genes specifically enriched in the coelomocyte branch (anterior) and muscle branch (posterior) of the MSppapa daughters, respectively; gray open circles denote the corresponding heterogeneity index of the identical genes in the MSppapp daughters. (C, D) Spatiotemporal expression distributions of (C) the coelomocyte precursor-specific marker *let-381* and (D) the muscle-specific marker *duxl-1*, mapped onto the MSppap lineage tree. (E) 3D

morphodynamic reconstructions in four representative wild-type embryos (Samples 3, 4, 6, and 8), including the morphological dynamics and the spatial arrangement of the successive candidate receptor cells (MSppap and MSppapa) with their respective candidate ligand source cells, alongside the MSppapa daughters. (F, G) Temporal morphodynamics of the (F) maximum projection sphericity and (G) Hayakawa flatness ratio for MSppap and its descendants. Curve colors correspond to the lineage branches tracked in (A). Solid lines and shaded areas represent the mean ± standard deviation (STD) across the eight wild-type embryos, with time $t = 0$ set to the birth of the mother receptor cell MSppap. (H) Signed morphological heterogeneity between daughter cells for volume, $(V_a - V_p)/(V_a + V_p)$, and surface area, $(S_a - S_p)/(S_a + S_p)$, between the daughters of the candidate receptor MSppapa (pink boxes) and its non-candidate sister MSppapp (gray boxes). The sign indicates the direction of daughter-cell differences, whereas the magnitude reflects their degree of heterogeneity.

## Discussion and Conclusion

Although signaling pathways play a vital role across various species, systematically resolving cell–cell interactions and linking them to downstream cellular responses remains challenging. In this study, we developed a computational framework that integrates spatiotemporal gene expression profiles, spatial constraints, and downstream molecular and morphological differentiation to systematically infer signaling interactions between individual cells and link them to downstream cellular responses. Applied to Wnt signaling during *C. elegans* embryogenesis, the framework identified 126 putative Wnt communication pairs involving 29 candidate receptor cells (Figure 3), demonstrating its biological interpretability across three developmental scenarios. Fluorescent reporter profiles and single-cell RNA sequencing data provided complementary evidence of gene expression divergence between the daughters of candidate receptor cells (Figure 4). Representative candidates included embryonic progenitors of larval Wnt-responsive cells (*e.g.*, H1, V3R, and P7/8R), with the H0/H1 progenitors and their candidate ligand sources exhibiting bilateral spatial correspondence at closely matched developmental times (Figure 5). Apoptotic descendants of candidate receptor cells exhibited spatial relationships with sister or cousin cells, with their associated morphological dynamics consistent with putative intra-lineage engulfment across multiple embryos (Figure 6). In the coelomocyte-producing lineage, successive candidate receptor cells and their corresponding ligand sources shared mother–daughter relationships, suggesting intergenerational transmission of Wnt signaling (Figure 7). By using the invariant lineage as a common reference across embryos, experimental modalities, and studies, our framework connects inferred one-to-one ligand–receptor pairs with descendant responses, translating integrated molecular, spatial, and morphological evidence into testable hypotheses for experimental validation.

### *Methodological evaluation*

The methodological highlights of this study lie in three aspects, including spatial constraints conserved across physical conditions, the identification of signaling sources, and the cross-scale integration of molecular, lineage, and morphological information. First, our method extracts cell pairs that maintain stable contacts across 8 uncompressed and 17 longitudinally mechanically-compressed wild-type embryos, which ensures that candidate communication relationships are built upon topological adjacencies that are highly conserved across physical conditions. Compared to conventional spatial omics methods that rely on spatial distance or co-localization constraints for signal inference, this strategy prioritizes candidate communication pairs whose spatial relationships persist across mechanical conditions [Guignard et al., *Science*, 2020; Dimitrov et al., *Nat. Cell Biol.*, 2024]. Second, while downstream readouts of the Wnt/β-catenin asymmetry (WBA) pathway (*e.g.*, POP-1 and SYS-1 distributions) can detect potential Wnt-responsive cells [Zacharias et al., *PLoS Genet.*, 2015], certain lineage-associated differences can solely depend on Frizzled receptors rather than Wnt ligands [Amin et al., *Dev. Biol.*, 2009; Zacharias et al., *PLoS Genet.*, 2015]. By integrating gene expression profiles, cell lineage identities, and physical contact networks into a unified framework, our approach explicitly specifies the ligand source cells and establishes one-to-one ligand–receptor cell pairs. The developmental scenarios are supported by previous genetic studies of Wnt-related processes, demonstrating that they are not established occasionally through phenotypic co-occurrence [Cabello et al., *PLoS Biol.*, 2010; Gleason & Eisenmann, *Dev. Biol.*, 2010; Owraghi et al., *Dev. Biol*., 2010; Minor et al., *Development*, 2013].

### *Biological insights*

Bilaterally symmetric candidate communication pairs provide a new perspective for understanding embryonic spatial organization. Although the left-right correspondences across multiple lineages in *C. elegans* have been well documented [Sulston et al., *Dev. Biol.*, 1983; Pohl & Bao, *Dev. Cell*, 2010], how bilateral spatial organization relates to local signaling during development remains incompletely understood. In this study, we identified left-right corresponding candidate Wnt receptor cells in the embryonic mother cells generating H0/H1, along with their respective candidate ligand sources. Notably, this spatial correspondence emerges progressively through successive cell divisions and migrations, rather than manifesting as a perfectly symmetric arrangement from the early stages. Signaling inputs may help coordinate left–right patterning, while the emerging spatial organization may, in turn, provide comparable communication environments for the bilateral lineages. Although current data cannot distinguish between these causal directions, these findings provide a basis for investigating bilaterally corresponding signaling pairs and for exploring how local communication environments relate to left-right tissue organization across species.

The ancestor-descendant connections identified in our candidate communication networks raise the critical question of how signaling effects are propagated across cell divisions. The identification of a group of mother cells (*i.e.*, ABplaaapp, ABarpappp, ABprappap) as embryonic candidate receptors provides a lineage connection to reported Wnt-associated responses in H1, V3R and P7/8R during larval development, while the coelomocyte lineage demonstrates a more direct, mother-daughter continuity of receptor cell identity. However, it remains to be investigated whether the continuity of responses along a lineage is driven by the transgenerational inheritance of an initial signal-induced cellular state, or relies on *de novo* local signaling inputs received by each successive generation. Future targeted perturbations of ligand and receptor cells across specific developmental generations will be necessary to ascertain whether a Wnt signal relay mechanism exists *in vivo* [Bischoff & Schnabel, *PLoS Biol.*, 2006], and to evaluate whether local communication networks are dynamically reconstructed as both ligand and receptor cells undergo successive division.

Within the inferred communication networks, some descendants of candidate Wnt receptor cells undergo apoptosis, with morphology and proximity patterns suggesting local engulfment by sister or cousin cells. Although specific Wnt pathway components are involved in corpse clearance in *C. elegans* [Cabello et al., *PLoS Biol.*, 2010], how particular engulfment pairings arise within lineages and recur across embryos remains unresolved. Wnt signaling might couple apoptotic fate specification to the identity of the engulfing cell, or provide spatial prerequisites conducive to clearance by influencing cell division, positioning, or morphology. Furthermore, since lineage relationships and spatial proximity are inherently coupled, current observations cannot definitively determine whether the recurrence of candidate engulfing partners is dictated by lineage identity, local geometry, or both. Experiments that distinguish apoptotic fate specification, engulfing-cell selection, and clearance execution could clarify the contribution of Wnt signaling to these processes.

### *Experimental implications*

The computational pipeline proposed here provides an applicable framework not only supports inference of candidate Wnt signaling pairs in *C. elegans*, but also be adapted to other signaling pathways and species using appropriate molecular readouts, spatial criteria, and phenotypic features. The predicted cell pairs also offer specific targets for experimental validation. For instance, targeted laser ablation of candidate ligand source cells, or genetic perturbation of ligand and receptor expression within the corresponding lineages, could be employed to trace whether the receptor cells and their descendants retain their expected differentiation programs or cellular behaviors. The cellular behaviors associated with putative Wnt signaling in this study also motivate experiments in human cells and tissue models to assess whether comparable Wnt-dependent relationships occur in these systems. Finally, the association of a candidate receptor cell with multiple candidate ligand sources raises the possibility of redundant, cooperative, or stage-specific inputs. Future studies testing whether these ligand cells compensate for one another, synergistically provide joint inputs, or operate at distinct developmental stages will help reveal how their contributions are organized.

### *Limitations and future work*

Although our framework provides inferential evidence for Wnt signaling pairs at single-cell resolution, computational predictions cannot substitute for direct causal verification. First, while lineage-based alignment bridges complementary modalities across datasets, simultaneous measurements of signal production, reception, and downstream responses within individual living embryos would further resolve their temporal relationships. Second, the inferred network may also omit additional Wnt interactions involving cells outside the candidate receptor set, including those mediated by signaling over longer distances, transient contacts, unmeasured ligands, or downstream responses beyond our current assessment. Incorporating more comprehensive ligand and receptor expression profiles, broader coverage of later developmental stages, and targeted genetic perturbations could extend the network and test causal links between candidate signal sources and the responses of receiving cells and their descendants.

Future work could integrate biophysical models of cell mechanics with molecular signaling dynamics to investigate the reciprocal interplay among signaling activity, cell geometry, and tissue organization during development. Beyond pairwise cell interactions, the framework could be extended to infer communication between sublineages or defined cell populations by adapting the expression, spatial, and morphological criteria to these units of analysis. Combining group-level expression profiles with available morphological measurements from individual cells could enable the analysis of datasets lacking complete single-cell segmentation and help connect intercellular signaling to collective behaviors, such as coordinated migration and tissue remodeling. Finally, adapting this framework to signaling pathways beyond Wnt and to diverse biological systems may not only help uncover fundamental principles of developmental coordination, but also clarify how dysregulated cellular communication contributes to pathological processes, thereby promoting future diagnostic and therapeutic research.

## Key Points

- A data-driven computational pipeline was developed to systematically infer candidate cell–cell signaling networks at single-cell resolution by integrating gene expression, spatial constraints, and morphological heterogeneity.
- Applied to the model organism *Caenorhabditis elegans*, this framework identifies 126 putative Wnt communication pairs involving 29 candidate receptor cells during embryogenesis, with daughter-cell gene expression divergence supported by targeted fluorescent reporters and single-cell RNA sequencing data.
- Putative Wnt signaling pairs involving embryonic progenitors of larval Wnt-responsive cells reveal bilateral spatial correspondence and suggest intergenerational inheritance of signaling across developmental stages.
- Apoptotic descendants of candidate Wnt receptor cells exhibit spatial and morphological patterns consistent with putative engulfment by sister or cousin cells.
- Consecutive candidate receptor generations and related ligand sources suggest a potential intergenerational transmission of Wnt signaling during coelomocyte specification.

## Supplementary material

Supplementary material is available at XXX online.

Supplementary Information accompanies this manuscript and provides additional methodological details and supporting results. Supplementary Figures S1–S5 present lineage-resolved expression profiles for genes encoding the nine Wnt-related proteins, intermediate and final results of the computational pipeline, spatial and lineage relationships of candidate signaling pairs associated with H0/H1 and V3R/P7/8R progenitors, geometric models and quantitative analyses supporting putative intra-lineage engulfment, and single-cell transcriptomic comparisons of gene expression heterogeneity between the coelomocyte-producing and muscle branches, respectively. Supplementary Tables S1–S5 list the mathematical formulas of morphological features; cells satisfying the intermediate screening pipeline; the 126 putative Wnt ligand–receptor cell pairs, together with their associated genes, daughter-cell fates, and morphological features; the daughter-enriched marker genes identified from fluorescent reporter profiles; and the previously reported Wnt-responsive cells and their associated developmental functions, respectively.

## Funding

This work was financially supported by the Major Program of the National Natural Science Foundation of China (No. 12090051).

## Data availability

The datasets analyzed in this study were obtained from the publicly available resources described by Guan et al., *Nat. Commun.*, 2025 and Cao et al. *Nat. Commun.*, 2020. The original imaging and morphological datasets are available through Figshare at https://doi.org/10.6084/m9.figshare.24768921 and https://doi.org/10.6084/m9.figshare.12839315, respectively. Quantitative cell morphology and gene expression data are accessible through the CMOS database (https://bcc.ee.cityu.edu.hk/cmos). The embryonic single-cell RNA sequencing dataset published by Packer et al., *Science*, 2019 is available from the Gene Expression Omnibus under accession number GSE126954 (https://www.ncbi.nlm.nih.gov/geo/query/acc.cgi?acc=GSE126954). Processed data generated in this study are provided in the Supplementary Data. All source code is available at 10.5281/zenodo.25030149.

## Author contributions

Yixuan Chen, Hongli Wang and Guoye Guan designed the study and developed the method. Yixuan Chen analyzed the results, performed visualization, and wrote the original manuscript. Hongli Wang and Guoye Guan revised the manuscript and supervised the study. All authors read and approved the final manuscript.

## Acknowledgments

We thank Prof. Zhongying Zhao, Dr. Ming-Kin Wong, and Lu-Yan Chan for their explanation of knowledge and data for Wnt signaling pathway. The authors thank the anonymous reviewers for their valuable suggestions.

The authors acknowledge the use of Gemini 3.1 Pro Preview (Google), accessed through Google AI Studio (https://aistudio.google.com/) for language polishing and GPT-6 Astra (OpenAI), accessed through ChatGPT (https://chatgpt.com/) for assistance with checking spelling and grammar, and reviewing reference accuracy. The authors reviewed and revised the AI-assisted material before incorporating them into the manuscript. The authors take full responsibility for the final manuscript, including its scientific content, figures, and references.

## Conflict of interest

None declared.

# Supplementary Tables

Table S1. Definitions and mathematical formulas of the 14 quantitative cellular morphological features [Guan et al., *Membranes*, 2024]. $V$ and $S$ represent the volume and surface area of the raw region enclosed by the cell membrane, respectively. $V_{\text{convex}}$ and $S_{\text{convex}}$ represent the volume and surface area of the 3D convex hull of the cell, respectively. The variables $a, b,$ and $c$ denote the major, intermediate, and minor axes of the equivalent 3D ellipsoid extracted via principal component analysis (PCA), constrained by $a \geq b \geq c$. Cell volume ($V$) and surface area ($S$) are measured in $\mu m^3$ and $\mu m^2$, respectively. The remaining 12 features are dimensionless.

| Morphological feature | Volume | Surface area | General sphericity | Diameter sphericity | Intercept sphericity |
| --- | --- | --- | --- | --- | --- |
| Mathematical formula | $V$ | $S$ | $\frac{\sqrt[3]{36\pi V^2}}{S}$ | $\frac{\sqrt[3]{6V/\pi}}{a}$ | $\sqrt[3]{\frac{bc}{a^2}}$ |
| **Morphological feature** | **Maximum projection sphericity** | **Hayakawa roundness** | **Spreading index** | **Elongation ratio** | **Pivotability index** |
| Mathematical formula | $\sqrt[3]{\frac{c^2}{ab}}$ | $\frac{V}{S\sqrt[3]{abc}}$ | $\frac{\sqrt[3]{36\pi V_{\text{convex}}^2}}{S_{\text{convex}}}$ | $\frac{a}{b}$ | $\frac{c}{b}$ |
| **Morphological feature** | **Wilson flatness index** | **Hayakawa flatness ratio** | **Huang shape factor** | **Corey shape factor** | |
| Mathematical formula | $\frac{c}{a}$ | $\frac{a+b}{2c}$ | $\frac{b+c}{2a}$ | $\frac{c}{\sqrt{ab}}$ | |

# Supplementary Figures

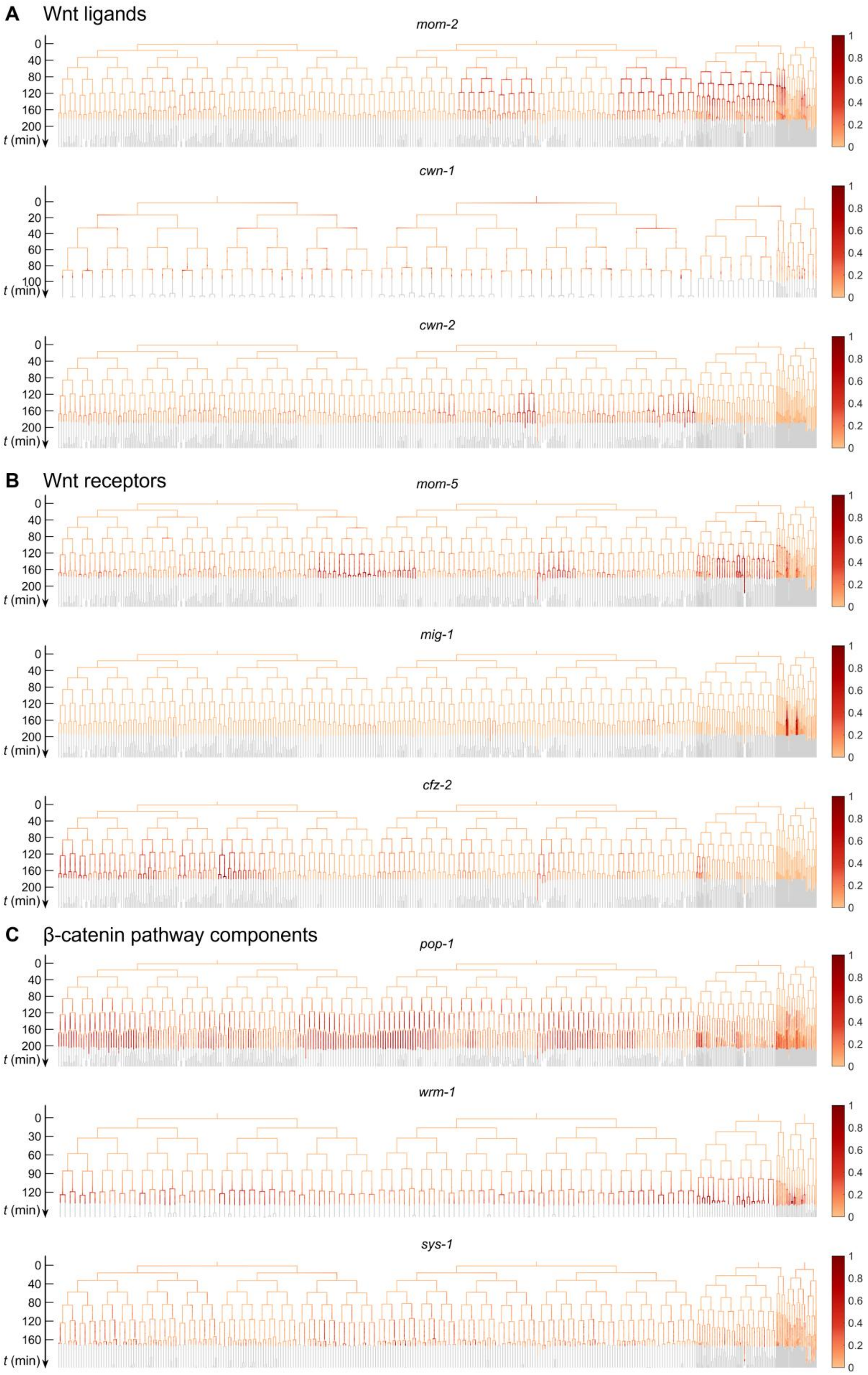

A Wnt ligands
mom-2
0 40 80 120 160 200
t (min)
1 0.8 0.6 0.4 0.2 0
cwn-1
0 20 40 60 80 100
t (min)
1 0.8 0.6 0.4 0.2 0
cwn-2
0 40 80 120 160 200
t (min)
1 0.8 0.6 0.4 0.2 0
B Wnt receptors
mom-5
0 40 80 120 160 200
t (min)
1 0.8 0.6 0.4 0.2 0
mig-1
0 40 80 120 160 200
t (min)
1 0.8 0.6 0.4 0.2 0
cfz-2
0 40 80 120 160 200
t (min)
1 0.8 0.6 0.4 0.2 0
C β-catenin pathway components
pop-1
0 40 80 120 160 200
t (min)
1 0.8 0.6 0.4 0.2 0
wrm-1
0 30 60 90 120
t (min)
1 0.8 0.6 0.4 0.2 0
sys-1
0 40 80 120 160
t (min)
1 0.8 0.6 0.4 0.2 0

Figure S1. Spatiotemporal expression profiles of genes encoding Wnt-related proteins during *C. elegans* embryogenesis, mapped onto the invariant cell lineage tree averaged across eight wild-type embryos. (A) Lineage-resolved gene expression of Wnt ligands: *mom-2* [Guan et al., *Nat. Commun.*, 2025], *cwn-1* [Murray et al., *Genome Res.*, 2012; Packer et al., *Science*, 2019], and *cwn-2* [Guan et al., *Nat. Commun.*, 2025]. (B) Lineage-resolved gene expression of Wnt receptors: *mom-5*, *mig-1*, and *cfz-2* [Guan et al., *Nat. Commun.*, 2025]; and (C) Lineage-resolved WBA components: *pop-1* [Ma et al., *Nat. Methods*, 2021], *wrm-1* [Packer et al., *Science*, 2019], and *sys-1* [Packer et al., *Science*, 2019].

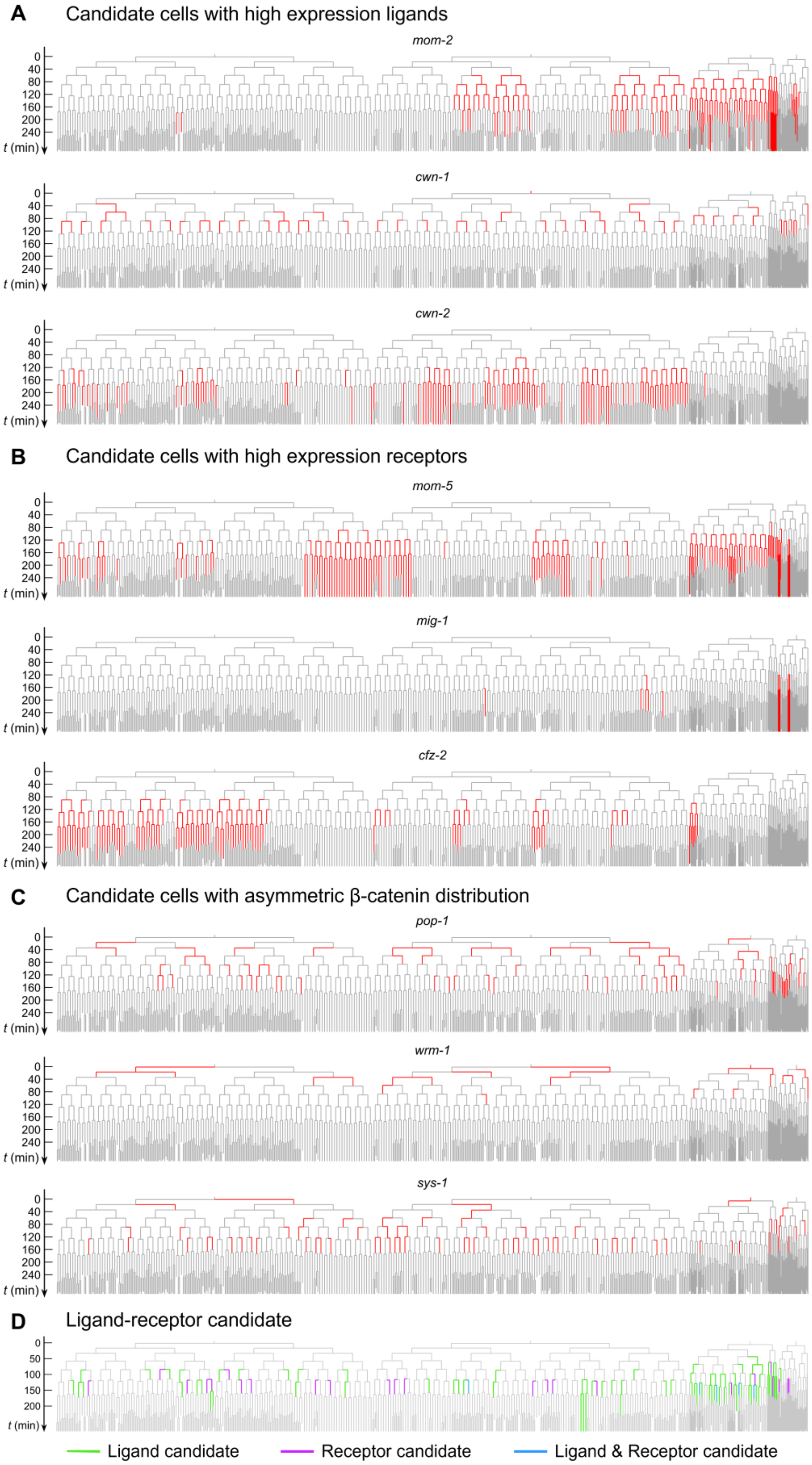

Figure S2. Step-by-step identification of candidate Wnt ligand and receptor cells corresponding

to the computational screening pipeline. (A–B) Based on the binarization of temporal expression profiles (see Materials and Methods), candidate cell populations highly expressing (A) Wnt ligands (*i.e.*, *mom-2*, *cwn-1*, *cwn-2*) and (B) Wnt receptors (*i.e.*, *mom-5*, *mig-1*, *cfz-2*) within specific temporal windows are highlighted in red on the developmental lineage trees. The union sets of all high-expression candidate ligand and receptor cells are detailed in Supplementary Table S2. (C) Candidate receptor mother cells (highlighted in red on the lineage trees) filtered by the relative expression asymmetry of β-catenin-related components (*i.e.*, *pop-1*, *wrm-1*, *sys-1*) between their anterior and posterior daughters. The union set of candidate cells screened via the WBA pathway asymmetry is also provided in Supplementary Table S2. (D) The candidate Wnt signaling cells are mapped onto the lineage tree following the complete computational screening pipeline, where green branches represent ligand cells, purple branches indicate receptor cells, and blue branches denote cells functioning simultaneously as both ligand sources and receptor cells. Details of all identified one-to-one Wnt ligand-receptor putative communication pairs are listed in Supplementary Table S3.

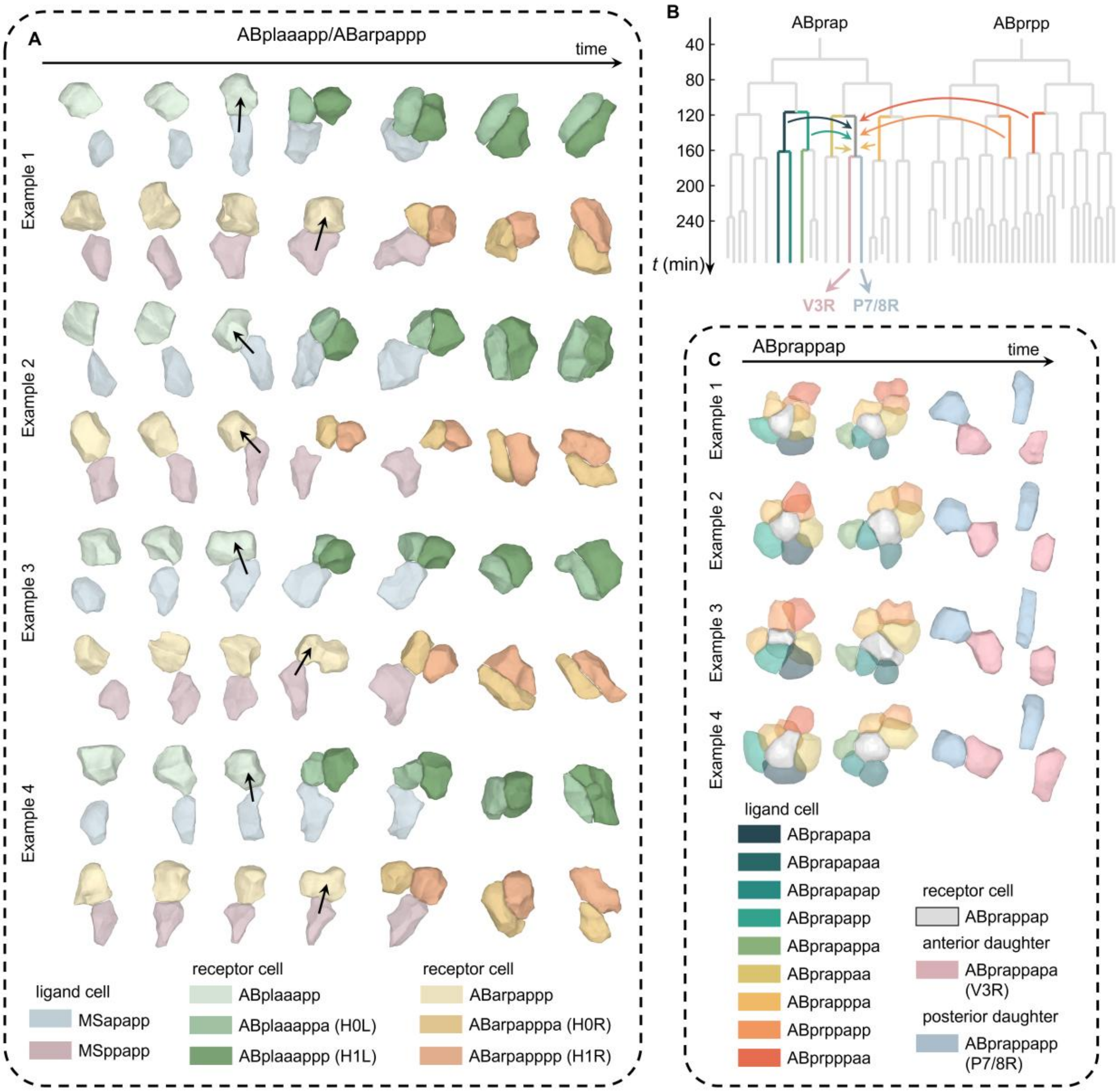

Figure S3. Spatiotemporal contacts and lineage relationships of candidate Wnt receptor cells, including ABplaaapp/ABarpappp and ABprappap. (A) 3D reconstructions of spatial ligand-receptor contacts and subsequent morphodynamics after receptor cell division in four representative uncompressed wild-type embryos (Samples 2, 5, 6, and 8). For each embryo, the top and bottom rows display the MSapapp–ABplaaapp and MSppapp–ABarpappp cell pairs, respectively. The ABplaaapp lineage (H0L/H1L) is colored in greens, the ABarpappp lineage (H0R/H1R) is colored in yellow-oranges, and their corresponding ligand cells are marked in light blue and dusty pink. Black arrows indicate the direction of inferred Wnt signal transduction. (B) Lineage relationships mapping multiple candidate ligand cells to the receptor cell ABprappap. Colored curved arrows, corresponding to the specific ligand cells, specify the inferred directions of Wnt signal transduction. (C) Spatiotemporal contacts between the candidate receptor cell ABprappap and its multiple candidate ligand cells, alongside the morphological evolution of its daughters V3R and P7/8R. The nine candidate ligand cells are distinguished by different colors as indicated in the legend; the receptor ABprappap is shown in off-white, with its anterior daughter V3R and posterior daughter P7/8R labeled in pink and light blue, respectively.

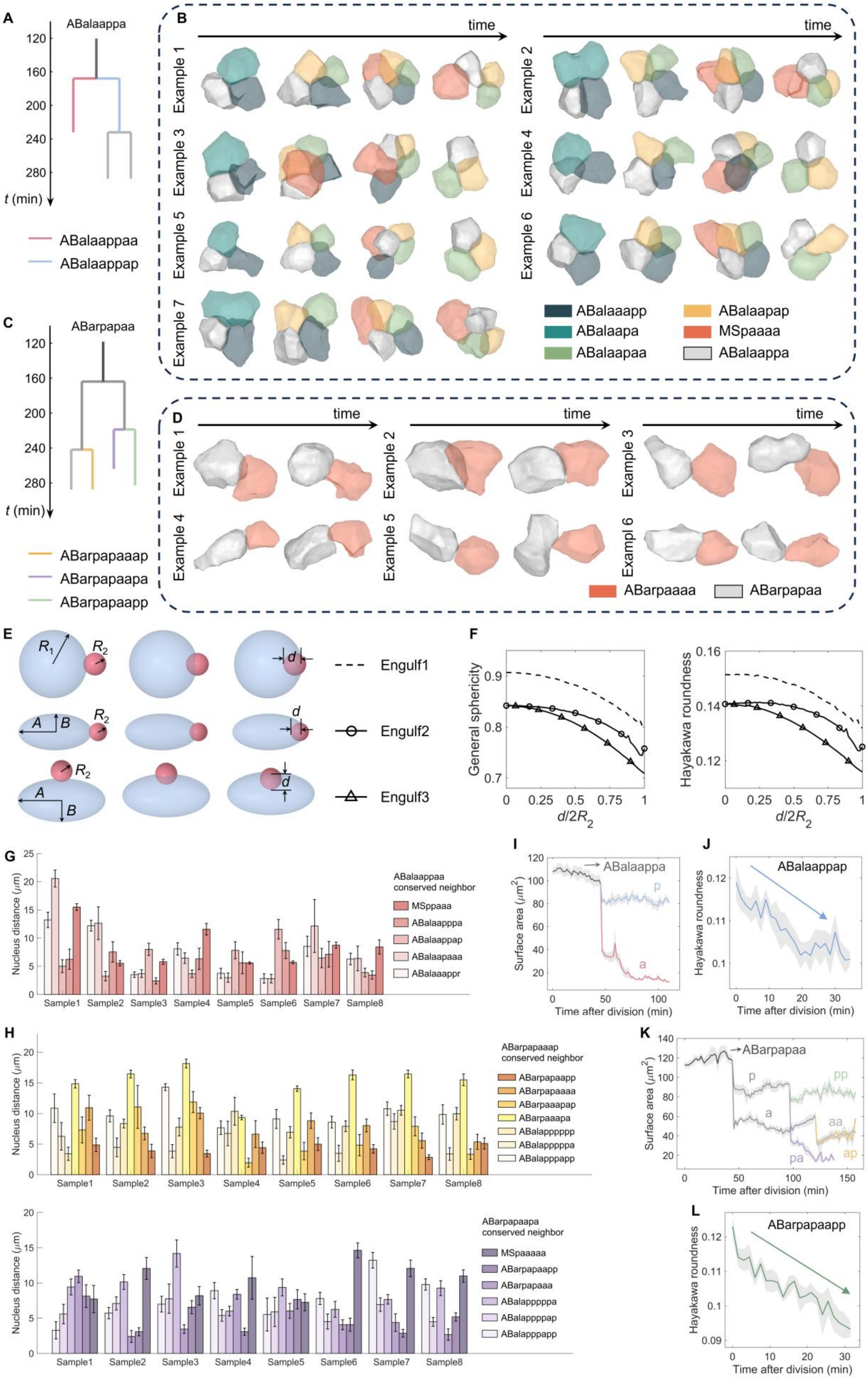

A
ABalaappa
120
160
200
240
280
$t$ (min)
ABalaappaa
ABalaappap
B
time
time
Example 1
Example 2
Example 3
Example 4
Example 5
Example 6
Example 7
ABalaaapp
ABalaapa
ABalaapaa
ABalaapap
MSpaaaa
ABalaappa
C
ABarpapaa
120
160
200
240
280
$t$ (min)
ABarpapaaap
ABarpapaapa
ABarpapaapp
D
time
time
time
Example 1
Example 2
Example 3
Example 4
Example 5
Exampl 6
ABarpaaaa
ABarpapaa
E
$R_1$
$R_2$
$d$
Engulf1
$A$
$B$
$R_2$
$d$
Engulf2
$R_2$
$A$
$B$
$d$
Engulf3
F
General sphericity
0.9
0.8
0.7
0 0.25 0.5 0.75 1
$d/2R_2$
Hayakawa roundness
0.16
0.14
0.12
0 0.25 0.5 0.75 1
$d/2R_2$
G
Nucleus distance ($\mu$m)
25
20
15
10
5
0
Sample1 Sample2 Sample3 Sample4 Sample5 Sample6 Sample7 Sample8
ABalaappaa conserved neighbor
MSppaaa
ABalaapppa
ABalaappap
ABalaapaaa
ABalaaappr
H
Nucleus distance ($\mu$m)
20
15
10
5
0
Sample1 Sample2 Sample3 Sample4 Sample5 Sample6 Sample7 Sample8
ABarpapaaap conserved neighbor
ABarpapaapp
ABarpapaaaa
ABarpaaapap
ABarpaaapa
ABalapppppp
ABalapppppa
ABalapppapp
Nucleus distance ($\mu$m)
20
15
10
5
0
Sample1 Sample2 Sample3 Sample4 Sample5 Sample6 Sample7 Sample8
ABarpapaapa conserved neighbor
MSpaaaaa
ABarpapaapp
ABarpapaaa
ABalapppppa
ABalappppap
ABalapppapp
I
Surface area ($\mu m^2$)
120
100
80
60
40
20
ABalaappa
p
a
0 50 100
Time after division (min)
J
Hayakawa roundness
0.12
0.11
0.1
ABalaappap
0 10 20 30
Time after division (min)
K
Surface area ($\mu m^2$)
140
120
100
80
60
40
20
ABarpapaa
p
a
pp
aa
pa
ap
0 50 100 150
Time after division (min)
L
Hayakawa roundness
0.12
0.11
0.1
0.09
ABarpapaapp
0 10 20 30
Time after division (min)

Figure S4. Spatial and morphological evidence of apoptosis-associated candidate Wnt communication and putative engulfment processes. (A) Lineage relationships and (B) 3D morphological reconstructions of the dynamic spatial contacts between candidate Wnt receptor cell ABalaappa and their ligand source cells across seven wild-type embryos (Samples 1–5, 7, and 8). (C) Lineage relationships and (D) 3D morphological reconstructions of the dynamic spatial contacts between candidate Wnt receptor cell ABarpapaa and their ligand source cells across six wild-type embryos (Samples 2–6 and 8). (E) Conceptualized geometric models of three engulfment scenarios, with the putative engulfing and apoptotic cells depicted in blue and pink, respectively. Engulf1 approximates both cells as spheres, with $R_1$ and $R_2$ representing the radii of the engulfing and apoptotic cells. Engulf2 and Engulf3 model the engulfing cell as an ellipsoid, simulating the apoptotic cell embedding along the major axis ($A$) and minor axis ($B$) of the ellipsoid, respectively. $d$ denotes the geometric embedding depth. (F) Theoretical dynamic curves of general sphericity (left) and Hayakawa roundness (right) as functions of the dimensionless embedding depth ($d/2R_2$) derived from the three models. (G–H) Internuclear distances between apoptotic cells and their conserved neighbors within individual embryos for (G) ABalaappaa, and (H) ABarpapaaap (top) and ABarpapaapa (bottom), corresponding to the Figure 6D, F, and H, respectively. (I, K) Surface area dynamics of (I) ABalaappa and its daughters, and (K) ABarpapaa and its descendants over two consecutive divisions. The starting time $t = 0$ marks the birth of the respective receptor mother cells (ABalaappa and ABarpapaa). (J, L) Temporal morphodynamics of the Hayakawa roundness for the putative engulfing cells (J) ABalaappap and (L) ABarpapaapp. Note that the panels (I, J) and (K, L) exclusively incorporates embryos that support the corresponding intra-lineage engulfment events (Samples 1–5, 7, and 8 for I, J; Samples 2–6 and 8 for K, L).

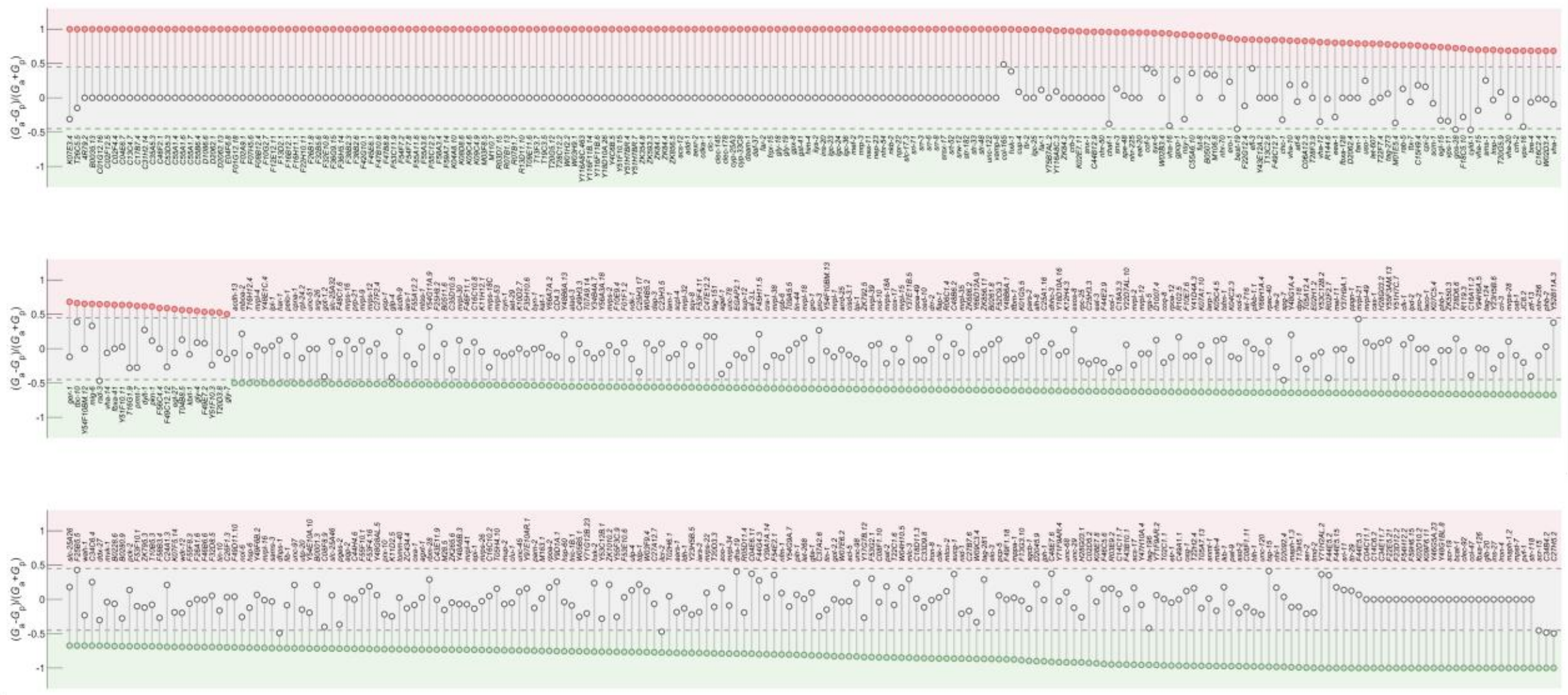

Figure S5. Branch-specific gene expression heterogeneity analysis of the MSppapa lineage based on single-cell transcriptomics. Comparison of downstream gene expression heterogeneity between the daughters of the candidate receptor MSppapa and its non-candidate sister MSppapp, utilizing a single-cell RNA sequencing (scRNA-seq) dataset profiling over 20,000 genes [Packer et al., *Science*, 2019]. The *y*-axis denotes the relative heterogeneity index, defined as $(E_a - E_p)/(E_a + E_p)$, where $E_a$ and $E_p$ represent the scRNA-seq expression levels in the anterior and posterior daughters, respectively. Red and green solid dots indicate candidate marker genes specifically enriched in the coelomocyte branch (anterior daughter MSppapaa) and muscle branch (posterior daughter MSppapap) of the MSppapa lineage, respectively; gray open circles denote the corresponding heterogeneity index of the identical genes in the daughters of MSppapp. Genes are sorted in descending order based on the heterogeneity of the MSppapa daughters and are displayed continuously across three rows. The light red, gray, and light green shaded backgrounds demarcate regions of anterior enrichment, no significant expression bias, and posterior enrichment, respectively.